\documentclass[11pt,a4paper,onecolumn]{article}
\usepackage[T1]{fontenc}
\usepackage{lmodern}
\usepackage[margin=25mm,top=23mm,bottom=25mm,footskip=12mm]{geometry}
\usepackage{amsmath,amssymb,mathtools,amsthm}
\usepackage{booktabs,array,graphicx,xcolor}
\usepackage[font=small,labelfont=bf,labelsep=period]{caption}
\usepackage[final]{microtype}
\usepackage[numbers,sort&compress]{natbib}
\definecolor{ink}{RGB}{22,58,83}
\usepackage[unicode,colorlinks,allcolors=ink,
 pdftitle={From Quasisymmetry Rigidity to a Penalty Theory for Magnetic-Axis Design},
 pdfauthor={Li Hengyu},pdfsubject={The cost of breaking quasi-axisymmetry in magnetohydrodynamic equilibria},
 pdfkeywords={quasisymmetry rigidity, penalty theory, magnetic axis, stellarator design, near-axis expansion},
 pdfdisplaydoctitle]{hyperref}
\usepackage{bookmark}
\newcommand{\doi}[1]{\href{https://doi.org/#1}{doi:\nolinkurl{#1}}}
\allowdisplaybreaks[1]
\newcommand{\norm}[1]{\lVert #1\rVert}

\newcommand{\N}{\mathcal N}
\newcommand{\Id}{\mathrm{Id}}
\newcommand{\dd}{\,\mathrm d}
\newcommand{\op}[1]{\operatorname{#1}}
\newcommand{\bB}{\mathbf B}
\newcommand{\bvecm}{\mathbf m}
\newcommand{\bc}{\mathbf c}
\newcommand{\bI}{\mathbf 1}
\newcommand{\jet}{\mathcal J}
\newcommand{\calI}{\mathcal I}
\newcommand{\key}[1]{\par\smallskip\noindent\textit{#1}\enspace}
\newcommand{\aminus}{\mathbf a_{-}}
\newcommand{\aplus}{\mathbf a_{+}}
\newcommand{\Bax}{B_{\rm ax}}
\newcommand{\Rax}{R_{\rm ax}}
\newcommand{\RMS}{\mathcal B}
\newcommand{\Ec}{E_R^{\star}}
\newcommand{\supp}[1]{Sec.~\ref{#1} of the supplementary material}
\newtheorem{theorem}{Theorem}
\newtheorem{prop}[theorem]{Proposition}

\title{From Quasisymmetry Rigidity\\to a Penalty Theory for Magnetic-Axis Design}
\author{Li Hengyu\\[3pt]
  \small\textit{The University of Tokyo}\\[-1pt]
  \small\href{mailto:li-hengyu@g.ecc.u-tokyo.ac.jp}{li-hengyu@g.ecc.u-tokyo.ac.jp}}
\date{}
\begin{document}
\maketitle
\begin{abstract}
The Quasisymmetry Rigidity Theorem excludes noncircular magnetic axes in a class of toroidal equilibria with exact strong quasisymmetry. We study the quantitative design problem that arises when a noncircular axis is prescribed and boundary shaping is limited.
We define the penalty for breaking quasi-axisymmetry as the minimum root-mean-square variation of field strength in the toroidal Boozer angle over a specified radial region, with the axis held fixed.
Near a circular axis, four equilibrium derivatives select a displacement for which the curvature and torsion contributions cancel at leading order.
Under rank and nonresonance conditions, this cancellation raises the leading power of the observation radius from two to three in a cubic model of the first variation.
For a three-period perturbation of a 15 MA axisymmetric tokamak equilibrium, the selected direction attains 99.07\% of the largest axis amplitude in a linear model with bounded shaping shared across radii and responses. Reversing only the vertical displacement reduces the attainable amplitude from 10.16 to 2.78 mm.
At the selected 10 mm target, shaping reduces the core variation from 5.28 to 0.606 mT on the finest fixed-boundary grid, while the peak rms variation of the toroidal current density nearly quadruples.
The penalty can therefore guide axis selection and test whether the available shaping suffices to meet a field budget. The linear responses fail to reproduce the signed spectra of the finite equilibria, so exclusions remain conditional on the model.
\end{abstract}

\section{Introduction}\label{sec:intro}

A designer of a quasi-axisymmetric stellarator can vary the magnetic axis as well as the shapes of the surrounding flux surfaces. Suppose two candidate axes trace the same ellipse in a poloidal projection, but in opposite senses as the toroidal angle increases. They have identical radial excursions and opposite vertical displacements. If the boundary can move only a prescribed distance, can both designs meet the same field-quality requirement? Answering this question before optimizing a boundary would help determine which axes merit a full equilibrium and coil calculation.

The motivation comes from the distinction between exact and approximate quasisymmetry. The Quasisymmetry Rigidity Theorem (QSR, Theorem~1.2 of Ref.~\cite{qsr}) concerns smooth isotropic magnetohydrostatic equilibria on a solid torus. Under its hypotheses, a Euclidean rotation preserves the equilibrium and its flux surfaces. The hypotheses include a nowhere vanishing magnetic field, a global strong quasisymmetry pair with a single normally nondegenerate magnetic axis, and pressure constant on the labeled surfaces. The rotation may differ from the given symmetry generator. In particular, the axis must be a circle. Prescribing a noncircular axis therefore excludes this exact class. QSR gives no scale for the residual field error. The strong symmetry conditions involve the magnetic field and the symmetry generator~\cite{bkm,rhb,BKMPP}. A small set of field-strength harmonics alone cannot test them.

For design we focus on quasi-axisymmetry (QA). In Boozer coordinates, QA requires the magnetic field strength $B=|\bB|$ to be independent of the toroidal angle at fixed flux and poloidal angle~\cite{boozer,Boozer83,gb}. Symmetry of $B$ can constrain guiding-center motion even in a three-dimensional device. The pursuit of this property extends from early quasi-helically symmetric configurations~\cite{NZ} to fields with very small symmetry errors throughout a volume~\cite{lp}. In compact QA designs the attainable accuracy depends on the other physics constraints imposed during optimization~\cite{compact}. A small error in one configuration leaves open how much further shaping could reduce it at the same axis.

We call the least remaining root-mean-square (rms) field variation the \emph{penalty} for the prescribed axis. Its units are those of magnetic field. Its value depends on which surfaces are sampled, how the harmonics are weighted and which controls may vary. A penalty above the specified field budget rules out that target within the model, regardless of how the optimization is performed. A small lower bound alone leaves feasibility open. In a fusion design this distinction matters because a reduction in a magnetic symmetry metric has no universal conversion to a reduction in particle losses~\cite{metrics}. Even the damping of plasma flow near quasisymmetry depends on the spatial scales of the perturbation and on collisionality~\cite{helander,calvo,large}.

Two expansions help separate the geometric and engineering questions. Near-axis constructions order equilibrium quantities in distance from the magnetic axis~\cite{GBA,gb,LSI,LSPII,ls,direct}. They can reproduce the core geometry of numerically optimized configurations~\cite{fit} and allow broad searches over axis shapes~\cite{map}. Perturbation about axisymmetry instead orders the change in the equilibrium. In that setting QA can be imposed on a selected surface under suitable conditions~\cite{ph,plunk}. Dai, Zhang, and Wu~\cite{dzw} find a second-order obstruction in the \emph{displacement amplitude} at twice a resonant driving frequency on a pressure branch with lower-order QA. They also obtain a first-order cost in a toroidal vacuum under restrictions on the lower coefficients. We retain the driven frequency, let the lower coefficients adjust together and require a single solution over a range of radii.

\begin{figure}[tbp]
\centering
\includegraphics[width=.97\linewidth]{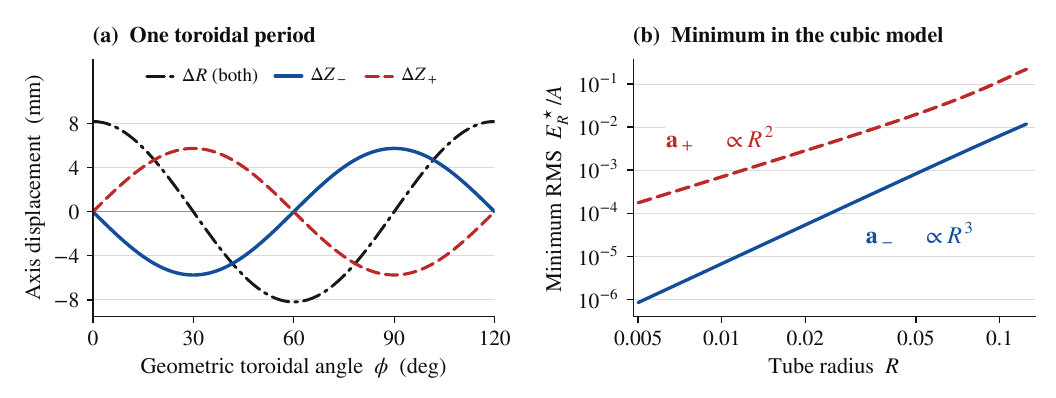}
\caption{Changing the sign of the vertical component at fixed axis amplitude. (a) The $n=3$ deformations have identical radial motion. The subscripts $-$ and $+$ denote the signs of the vertical sine amplitude. (b) Minimum normalized field variation per unit axis displacement in the local model, Eq.~\eqref{metric}. The two lines use the limiting direction $t$ and its reflection. The indicated powers apply as the tube radius $R$ tends to zero. Each value of $R$ allows a new minimization over the entire tube.}
\label{fig:local}
\end{figure}

The calculation leads to two decisions at different stages of design. First, four derivatives on a circular axis fix the relative sign and magnitude of the displacements in Fig.~\ref{fig:local} that cancel the leading field error. Second, a separate boundary model determines how far the axis can move under simultaneous limits on boundary motion and field errors in two radial bands. In a retrospective study of a three-period perturbation, the selected orientation admits a 10 mm axis amplitude. Its reflection fails even when the core field limit is removed. Finite fixed-boundary equilibria at the selected axis show why the current distribution and the signed field spectrum must be checked before accepting the resulting shape.

\section{The penalty for breaking quasi-axisymmetry}\label{sec:rows}

\subsection{Two signed components and one field observable}

Fix the origin and tilt of the cylindrical frame at an up-down symmetric axisymmetric reference. In one reflection sector, prescribe the toroidal harmonic $n\ge 2$ of its axis displacement by
\begin{equation}
 \Delta R_{\rm ax}=a_R\cos n\phi,\qquad
 \Delta Z_{\rm ax}=a_Z\sin n\phi,\qquad
 d=\frac{1}{\Rax}\begin{pmatrix}a_R\\a_Z\end{pmatrix},\qquad A=|d| .
 \label{axis}
\end{equation}
Here $\phi$ is the geometric toroidal angle and $\Rax$ is the reference axis radius.
As Fig.~\ref{fig:local}(a) illustrates, the dimensional amplitude $|\mathbf a|=(a_R^2+a_Z^2)^{1/2}$ is an amplitude in coefficient space.
The peak excursion is $\max(|a_R|,|a_Z|)$ and the rms excursion is $|\mathbf a|/\sqrt{2}$.
Changing both signs shifts the perturbation in $\phi$ by $\pi/n$. Changing one sign reverses the sense in which the ellipse is traversed.

Use the enclosed toroidal flux $\Phi_t$ to define two radii,
\begin{equation}
 r=\sqrt{\frac{\Phi_t}{\pi\Bax\Rax^2}},\qquad
 \rho=\sqrt{\frac{\Phi_t}{\Phi_{t,\rm edge}}}.
 \label{flux}
\end{equation}
The local coordinate $r$ uses the on-axis reference field strength $\Bax$. The numerical profiles use $\rho$, which equals unity at the boundary.
Let $\alpha,\zeta$ denote poloidal and toroidal Boozer angles. The poloidal angle increases clockwise from the outboard midplane of the reference.
The surface diagnostic in tesla is
\begin{equation}
 \RMS(\rho)=
 \left\langle\big(B-\langle B\rangle_\zeta\big)^2
 \right\rangle_{\alpha,\zeta}^{1/2}.
 \label{surface}
\end{equation}
Brackets denote uniform angular averages. For a radial band we average $\RMS^2$ uniformly in enclosed flux, then take the square root. This convention assigns no volume Jacobian to a sample.

\subsection{The penalty at fixed axis}

Let $\mathcal A(\mathbf a)$ be the set of admissible configurations realizing the prescribed axis coefficients $\mathbf a$. This set specifies the equilibrium model, the allowed shaping and the operating constraints. Let $\mathcal O$ extract the toroidally varying field coefficients on the chosen surfaces, including the square roots of their angular and radial weights. For a configuration $s$, write $B_s$ for its field strength. We define the QA penalty by
\[
 \mathcal P_{\mathcal A,\mathcal O}(\mathbf a)
      =\inf_{s\in\mathcal A(\mathbf a)}\|\mathcal O B_s\|_2 .
\]
For a continuous band the norm includes the corresponding flux integral. For a family of responses we take the supremum of the norms at fixed controls before minimizing. We set the penalty to infinity for an unattainable axis. Otherwise it is a field amplitude, which may be zero. A weight assigned to QA in an optimization objective is a separate choice.

Restricting the allowed shapes can only raise the infimum. Retaining fewer orthogonal harmonics with unchanged weights can only lower it. These observations permit a relaxed calculation to rule out a field budget and a feasible configuration to supply an upper bound. Both comparisons require the same target and compatible observations. In particular, omitting an inner flux region and renormalizing the remaining weights can change the rms in either direction.

\subsection{A near-axis projection}

To isolate the part constrained near the axis, project $B/\Bax$ onto $\cos n\zeta$ and the three pairs
$\cos(m\alpha)\cos(n\zeta)$, $\sin(m\alpha)\sin(n\zeta)$, $1\le m\le3$.
Write $f=(f_0,f_1,f_2,f_3)$ with $f_m$ a two-vector for $m>0$. On a tube $0\le r\le R$ the projected rms is
\begin{equation}
 E_R^2=\frac{2}{R^2}\int_0^R |f(r)|_w^2 r\dd r,\qquad
 |f|_w^2=\frac{f_0^2}{2}+\frac14\sum_{m=1}^3|f_m|^2 .
 \label{tube}
\end{equation}
The weights are the squared norms of the real angular functions. Orthogonality makes $\Bax E_R$ a lower bound on the full field-strength rms on the \emph{same} tube.

\subsection{Which change in axis geometry matters?}\label{sec:geometry}

Consider first the geometry of the displaced circle. Let $\delta\kappa_n$ and $\delta\tau_n$ denote the cosine amplitudes of the first variations of curvature and torsion, both multiplied by $\Rax$. With increasing $\phi$ and the usual right-handed cylindrical basis, they are
\begin{equation}
 \delta\kappa_n=(n^2-1)d_R,\qquad
 \delta\tau_n=-n(n^2-1)d_Z .
 \label{curvature}
\end{equation}
Reversing the vertical motion leaves the curvature perturbation unchanged and reverses the torsion perturbation. The equilibrium equations select a particular combination of these geometric changes,
\begin{equation}
 \mathcal F_n=C_\kappa(n)\,\delta\kappa_n-C_\tau(n)\,\delta\tau_n .
 \label{geometricdrive}
\end{equation}
For the regular backgrounds considered here, the cubic equations admit a first variation with zero field error through order $r^2$ in this sector precisely when $\mathcal F_n=0$. We call a unit displacement satisfying this condition $t$. Equivalently,
\begin{equation}
 C_\kappa(n)t_R+n C_\tau(n)t_Z=0 .
 \label{null}
\end{equation}
When both coefficients are nonzero, cancellation requires opposite signs of $d_R$ and $d_Z$ if $C_\kappa C_\tau>0$ and equal signs if $C_\kappa C_\tau<0$. If either coefficient vanishes, the leading constraint no longer distinguishes the two senses of traversal.

Only four derivatives of the circular reference are needed to select this direction. Define $x=R_{\rm cyl}/\Rax-1$, $z=Z/\Rax$, and $\bar p=\mu_0 p/\Bax^2$. Evaluate
\begin{equation}
 h=-\partial_x(B_Z/B_\phi),\quad a=\partial_z(B_R/B_\phi),\quad
 k=\partial_x\partial_z(B_R/B_\phi),\quad p_2=\partial_z^2\bar p
 \label{localinputs}
\end{equation}
on the magnetic axis. Here $a$ without a subscript denotes a field gradient. The first two derivatives set the leading ellipse of the flux surfaces and the on-axis rotational transform $\iota_0=\sqrt{ha}$ in our orientation. The mixed derivative measures how the vertical shear of the radial field-line pitch changes with major radius. The fourth is a pressure curvature. For $h,a>0$, put $\Delta=h-a$. Then
\begin{align}
 C_\kappa(n)&=2\big\{p_2+(2a-h)k+a\Delta[h(h+a)-1]\big\}
                   -(1+3a\Delta)n^2,\notag\\
 C_\tau(n)&=2k+\Delta(\iota_0^2-2n^2).
 \label{rule}
\end{align}
These formulas follow from the compatibility of two derivatives of the toroidal displacement (\supp{sec:geometryproof}). They determine the direction for a given $n$ without computing the entire cubic system. Deciding whether the remaining cubic cost is positive requires an additional rank test.

\subsection{Field coefficients constrained by force balance}

Smoothness across the axis allows only the powers $r^m,r^{m+2},\ldots$ in channel $m$. The cubic truncation takes the form
\begin{equation}
 f^{(3)}(r)=
 \big(y_0+r^2 y_{20},\quad r y_{11}+r^3 y_{31},\quad
              r^2 y_{22},\quad r^3 y_{33}\big).
 \label{polynomial}
\end{equation}
The first and second indices denote radial order and poloidal mode number. Thus $y_{11}$, $y_{31}$, $y_{22}$, and $y_{33}$ each contain two real coefficients.
Terms of different radial orders in a given channel interfere before the field is squared. In particular a small toroidally varying field at one radius can result from cancellation between the two terms in the first channel.

The magnetohydrodynamic (MHD) equations constrain these ten coefficients. In Boozer coordinates, the field strength fixes the change in the volume element up to flux functions. The covariant form of the same field constrains the displacement of the magnetic surfaces. Finally, radial force balance constrains the radial covariant component of the field. Eliminating that component and the surface displacements leaves, for the backgrounds considered here, three real conditions
\begin{equation}
        Hy+Dd=e,\qquad
 y=(y_0,y_{11},y_{20},y_{22},y_{31},y_{33})^T .
 \label{rows}
\end{equation}
The entries of $y$ in this expression are grouped by radial order. In a first variation, $d$ and $y$ are derivatives and $e=0$. The three rows follow by projecting the linearized equations onto combinations that annihilate the unobserved variables. Section~\ref{sec:finite} of the supplementary material gives the equations, their finite-displacement residual, and the construction from equilibrium data.

Denote by $H_{ij}$ the block multiplying $y_{ij}$. Suppose the four cubic columns $[H_{31},H_{33}]$ span a plane in the space of the three conditions, $[H_{31},H_{20}]$ is invertible, and $D$ has rank two. Projecting normal to the cubic plane eliminates every cubic coefficient. With $w_*$ the normal satisfying $w_*^TH_{20}=1$ we obtain
\begin{equation}
 w_*^T H_{\le2} y_{\le2}= b_2^Td,\qquad b_2=-D^Tw_* ,
 \quad (e=0).
 \label{drive}
\end{equation}
The right side is proportional to $\mathcal F_n$ in Eq.~\eqref{geometricdrive}. The left side can include $y_0$, $y_{11}$, and $y_{22}$ as well as $y_{20}$. Measuring $y_{20}$ alone cannot isolate this constraint. For $d$ along $t$, cubic terms can supply the remaining two conditions. The rank of $D$ ensures that some field variation is still required.

We require $b_2\ne0$ and exclude pressure resonances $n=j\iota_0$ for $j=1,2,3$. The rank and nonresonance conditions hold for the 15 MA reference equilibrium described in Sec.~\ref{sec:design} at $n=2$ through 6 and for a 10 MA variant at $n=3$. At a resonance the pressure equation must be solved with its additional compatibility conditions. Even away from resonance $D$ can lose rank. Any $d$ in its kernel then has zero cost in this model. A formal example is given in \supp{sec:geometryproof}.

\subsection{A directional minimum on the whole tube}\label{sec:metric}

Let $G_R$ be the Gram matrix of the ten terms of Eq.~\eqref{polynomial} in the norm \eqref{tube}.
Its entries are radial moments. The minimum field variation compatible with the three conditions at $e=0$ is
\begin{equation}
 \boxed{\displaystyle
  \Ec(d)=\min_{Hy=-Dd} E_R(f^{(3)})
    =\sqrt{d^T Q_R d},\qquad
  Q_R=D^T\big(HG_R^{-1}H^T\big)^{-1}D .}
 \label{metric}
\end{equation}
Thus $\Bax\Ec$ is the penalty in field units for the projected cubic first variation, with $\mathbf a=\Rax d$. This reduction to a $2\times2$ matrix follows by minimizing $y^TG_Ry$ with three Lagrange multipliers. The matrix $Q_R$ is unchanged by any nonsingular recombination of the equations. Its two principal values, the square roots of the eigenvalues of $Q_R$, measure rms field change per unit normalized axis displacement. This minimum allows every set of field coefficients obeying the retained equations. A prescribed family of boundaries may offer less freedom.

For small $R$ the two principal values obey
\begin{equation}
 s_{\rm large}=c_2 R^2[1+O(R^2)],\qquad
 s_{\rm small}=c_3 R^3[1+O(R^2)] ,
 \label{powers}
\end{equation}
where $c_2,c_3$ are positive and depend on the background and $n$.
The minimizing direction tends to $t$ with angular error $O(R^2)$, up to an overall sign. To see the physical origin of the two powers, suppose first that $b_2^Td\ne0$. The field cannot supply this combination through its cubic terms. On a thin tube the least expensive remaining terms are quadratic. When $b_2^Td=0$ the cubic terms suffice. Radial interference changes the prefactors of both laws. In particular, allowing $y_0$ to offset the flux average of $r^2y_{20}$ reduces the mean square of that channel by a factor of four.

The difference of one power of $R$ has a direct consequence for axis selection. For a fixed angle $\theta$ between $d$ and $t$, the leading quadratic error is $A c_2 R^2|\sin\theta|$. Near cancellation, this error competes with the cubic term. For bounded $\theta/R$, with angles in radians,
\begin{equation}
 \frac{\Ec(d)}{A c_3 R^3}=
 \sqrt{1+(\theta/\theta_c)^2}+o(1),\qquad
 \theta_c=\frac{c_3}{c_2}R .
 \label{angle}
\end{equation}
Thus a misalignment of $\theta_c$ doubles the leading mean-square error. The derivation in \supp{sec:proof} also explains why fitting each surface separately can hide this directional dependence.

\subsection{From the cubic model to finite displacements}\label{sec:correction}

A useful bound for an actual field must allow errors in both the equilibrium equations and the radial truncation. Write $S_R=HG_R^{-1}H^T$.
If the residual in Eq.~\eqref{rows} is $e$ and $|f-f^{(3)}|_w\le M r^4$ throughout the tube, the triangle inequality gives
\begin{equation}
 E_R(f)\ \ge\
 \left[ \Ec(d)-\norm{S_R^{-1/2}e}_2-\frac{MR^4}{\sqrt5}\right]_+ .
 \label{correction}
\end{equation}
Here $[x]_+=\max(x,0)$. The residual enters through the same three-dimensional metric as the axis drive. If an uncertainty in the background perturbs $H$ or $D$, its action on the coefficients and the axis must also be covered by this residual.

For two smooth equilibria in a common regular flux chart, the residual is quadratic in a measure $\eta$ of the changes in geometry and profiles specified in \supp{sec:finite}. Subtracting the equilibrium equations at the two endpoints gives this estimate. It requires no interpolation through a family of equilibria. In the stated rank regime the second term in Eq.~\eqref{correction} is $O(R^2\eta^2)$. For example, if $\eta=O(A)$ and $M=O(A)$, the corrections are smaller than even the cubic minimum as $R\to0$ with $A=o(R)$. This gives a lower bound in that limit. It does not construct an equilibrium attaining the minimum.

An axis measurement alone cannot bound $\eta$ or $M$. With a fixed remainder budget one can instead apply Eq.~\eqref{correction} on smaller subregions of the tube. The resulting powers of the displacement differ from the radius laws \eqref{powers}. On an annulus the field may even vanish at every observed radius while carrying the required variation closer to the axis. Sections~\ref{sec:tube}--\ref{sec:kernel} of the supplementary material quantify these limitations.

\section{Boundary shaping for a three-period deformation}\label{sec:design}

\subsection{Reference equilibrium and design constraints}

We perturb a numerical, up-down symmetric tokamak equilibrium with a plasma current of 15 MA. The reference boundary has a major radius of 6.2 m, a horizontal minor radius of 2.0 m and an elongation of 1.7. Its geometric triangularity is approximately 0.324. The central pressure is 640 kPa and the enclosed toroidal flux at the boundary is 119.5 Wb. The circular magnetic axis lies at $\Rax\simeq6.34$ m, where $\Bax\simeq5.66$ T. These values give $r\simeq0.409\rho$ by Eq.~\eqref{flux}.

The reference was supplied as a numerical test case for the fixed-boundary equilibrium module TASK/EQ~\cite{task}. Section~\ref{sec:grids} of the supplementary material specifies the boundary and profile inputs. The local expansion and the global calculations use separate numerical representations of the reference. No error bound relating them is available. The example uses no experimental data from ITER.

Equation~\eqref{localinputs} gives $h\simeq2.3174$, $a\simeq1.3610$, $k\simeq1.1506$ and $p_2\simeq-0.7054$. At $n=3$ both $C_\kappa$ and $C_\tau$ are negative. Equations~\eqref{null} and \eqref{rule} therefore select $a_Z/a_R\simeq-0.701$, or $-35.05^\circ$ from the positive radial-amplitude axis. Choose the two targets in Fig.~\ref{fig:local}(a),
\begin{equation}
  \aminus\simeq(8.187,-5.742)\ {\rm mm},\qquad
  \aplus\simeq(8.187,+5.742)\ {\rm mm}.
 \label{targets}
\end{equation}
Each has $|\mathbf a|=10$ mm. The first follows $t$ to numerical precision. At $R=0.10$, the cubic model gives $\Ec/A=0.00628$ and $0.115$ for the two orientations. These values describe a full tube in the absence of boundary constraints. We use the direction to select a comparison and compute the accessible field errors independently.

Let $\RMS_c$ and $\RMS_o$ be the rms values over core and outer bands, respectively. The core uses 12 radii from $\rho=0.08$ to $0.30$ at intervals of $0.02$. The outer band uses $\rho=0.30$ to $0.40$ at intervals of $0.02$ and $0.45$ to $0.95$ at intervals of $0.05$. We use the trapezoidal rule in $\rho^2$, normalized separately in each band. The core omits the innermost region required in Eq.~\eqref{tube}.

Consider a boundary displacement at $n=3$ with poloidal mode numbers up to six. There are 24 shape coefficients and two translations of the poloidal cross section. For a given model, the translations are adjusted to produce the prescribed axis. The same 24 shape coefficients act on both field bands and are used for every model. We limit the maximum displacement of corresponding boundary points to 29 mm. This metric includes tangential motion. It is sensitive to the chosen surface labels and has no direct interpretation as a coil clearance.

The response family consists of all convex combinations of seven numerical linearizations, three from VMEC++ and four from DESC~\cite{hw,vmec,desc}.
We mix the axis and field responses with the same weights \emph{before} determining the translations. The linear field norm uses the real $n=3$ channels with $0\le m\le8$.
Let $\lambda$ denote the mixture and $x$ the common shape vector. For a feasible target $\mathbf a$ the core penalty is
\begin{equation}
 \begin{aligned}
  \mathcal P_c(\mathbf a)&=\min_x\ \max_\lambda\ \RMS_c(\mathbf a,x;\lambda)\\
  \text{subject to}\quad
  \RMS_o(\mathbf a,x;\lambda)&\le9.50\ {\rm mT},\qquad
  g(\mathbf a,x;\lambda)\le29\ {\rm mm}
  \quad\text{for all }\lambda ,
 \end{aligned}
 \label{design}
\end{equation}
where $g$ denotes the peak displacement after translation. The limits are design choices for this example. The family represents a specified range of discrete models, with no probabilistic interpretation.

\subsection{A sign change can exclude the target}

\begin{figure}[tbp]
\centering
\includegraphics[width=.97\linewidth]{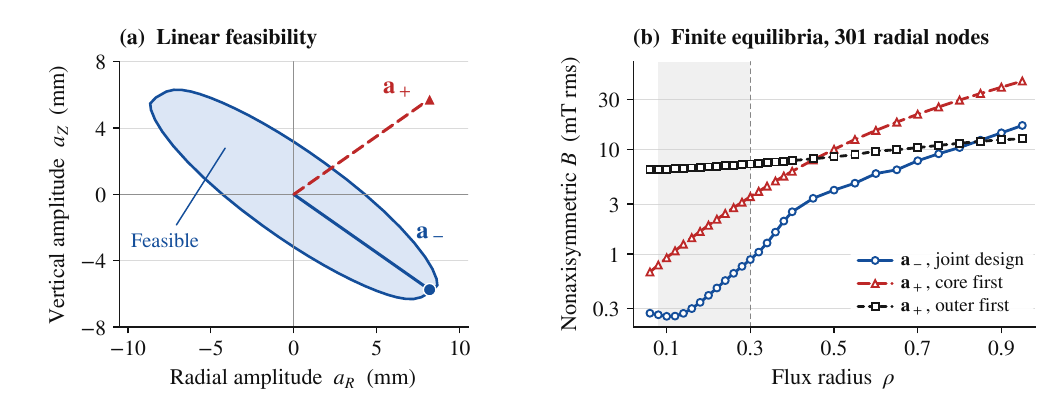}
\caption{Effect of reversing the vertical displacement. (a) Inner approximation to the feasible set for the linear family, with limits of 29 mm on boundary motion and 0.60 and 9.50 mT on core and outer rms. The radial gap to the outer bound is less than 0.66\% at every angle. The two markers have $|\mathbf a|=10$ mm. (b) Full retained rms on individual surfaces in finite VMEC++ calculations. The two shapes for $\aplus$ were chosen by minimizing the linear core and outer errors separately. Shading marks the core band. The lines connect sampled surfaces.}
\label{fig:region}
\end{figure}

The set of axis amplitudes for which the value in Eq.~\eqref{design} is at most $0.60$ mT is convex and centrally symmetric. At fixed $\lambda$ each constraint is a norm of a linear function of $\mathbf a$ and $x$. Convex combinations of feasible pairs therefore remain feasible, and negating both variables preserves every norm.
Figure~\ref{fig:region}(a) shows its marked dependence on direction. The maximum amplitude is about $10.16$ mm along $\aminus$, compared with $2.78$ mm along $\aplus$. The purely radial and purely vertical limits are $4.29$ and $3.17$ mm, respectively.

Maximizing over all axis directions gives a limiting amplitude of $10.254$ mm. Thus the direction selected by Eq.~\eqref{null} attains $99.07\%$ of the best amplitude in this model. The fraction is a retrospective comparison for one background and one choice of limits.

At a fixed amplitude of 10 mm the admissible directions occupy a narrow interval. With angles measured from the positive $a_R$ axis modulo $180^\circ$, all orientations from $-37.3^\circ$ to $-30.7^\circ$ are feasible. No direction outside $(-37.5^\circ,-30.6^\circ)$ is feasible. The shape can be reoptimized at each angle. The intervals describe the design freedom in choosing the axis. They give no tolerance for manufacturing errors at a fixed boundary.

At $\aminus$ the minimum worst-case core rms lies between $0.570$ and $0.571$ mT. At $\aplus$, even removing the core requirement entirely leaves a minimum worst-case outer rms above $10.36$ mT, exceeding the $9.50$ mT limit. The problem is infeasible. Conversely, dropping the outer limit and reoptimizing for the core gives a minimum above $2.29$ mT, more than four times the feasible core value for $\aminus$. The two relaxed minima use different shapes.

Does the exclusion arise because a single shape must work across different linearizations? With only the 29 mm boundary limit imposed, we repeated the outer-band minimization for each of the seven responses separately. Each response could use its own optimal shape. Even the smallest of the seven minima exceeds 10.08 mT. Thus the reflected target fails the outer requirement in each individual calculation as well.
Section~\ref{sec:hull} of the supplementary material derives bounds over the whole response family and the continuous boundary. A failure of an optimization algorithm to find a feasible point would by itself be insufficient to exclude a target.

\section{Finite fixed-boundary equilibria}\label{sec:test}

\subsection{Comparison at a common magnetic axis}

To test the boundary choices, we use stored finite-amplitude equilibria with the same specified pressure and enclosed-current profiles and fixed toroidal flux. In each calculation the 24 shape coefficients are held fixed. A secant iteration uses only the axis error to adjust the mean major radius and the two translations at each of $n=3$ and $6$. The translation-only comparison sets all 24 shape coefficients to zero and undergoes the same calibration.
We require the reconstructed axis to agree with its target to within $1\,\mu$m and allow 30 mm of total boundary motion after calibration. The finite outer-band test uses a 10 mT limit. The field norm now includes \emph{all} retained harmonics with nonzero toroidal mode number. Numerical details appear in \supp{sec:grids}.

On the 301-node VMEC++ grid the design for $\aminus$ gives $(\RMS_c,\RMS_o)=(0.54,9.38)$ mT. Reversing the sign and choosing the core-minimizing shape gives $(2.29,25.73)$ mT. Choosing the outer-minimizing shape instead gives $(6.87,10.43)$ mT. Figure~\ref{fig:region}(b) shows where the two choices redistribute the error. Both miss the finite outer limit. These observations apply to two particular shapes. The exclusion in Sec.~\ref{sec:design} applies only to the linear family.

Table~\ref{tab:design} holds the axis $\aminus$ fixed and compares the same non-translational shape with translations alone. On the 801-node grid, shaping reduces the core error by a factor of $8.71$ while lowering the outer error from $14.76$ to $9.40$ mT. The translation-only reference exceeds the outer limit. The shaped core rms of $0.606$ mT lies just above the $0.60$ mT level used to define the linear feasible set. Restricting the finite spectrum to the same $n=3$, $m\le8$ channels still gives $0.601$ mT. Higher toroidal harmonics alone therefore cannot account for the difference. Direct transfer to DESC missed the axis tolerance. Recalibrating the translations in DESC restored the target and gave an eightfold reduction.

\begin{table}[tbp]
\caption{Core and outer field-strength rms at the common axis $\aminus$. The gain is the ratio of the two core values using unrounded data. Both VMEC++ grids use three field periods. The DESC result includes its own translation adjustment.}
\label{tab:design}
\centering
\begin{tabular*}{.91\linewidth}{@{\extracolsep{\fill}}lrrrrr@{}}
\toprule
 &\multicolumn{2}{c}{Core rms (mT)}&&\multicolumn{2}{c}{Outer rms (mT)}\\
\cmidrule(lr){2-3}\cmidrule(l){5-6}
Calculation & Translations & Shaped & Gain & Translations & Shaped\\
\midrule
VMEC++ 301 &4.71&0.539&8.74&14.73&9.38\\
VMEC++ 801 &5.28&0.606&8.71&14.76&9.40\\
DESC       &4.39&0.543&8.08&14.81&9.20\\
\bottomrule
\end{tabular*}
\end{table}

\subsection{Current redistribution}

\begin{figure}[tbp]
\centering
\includegraphics[width=.97\linewidth]{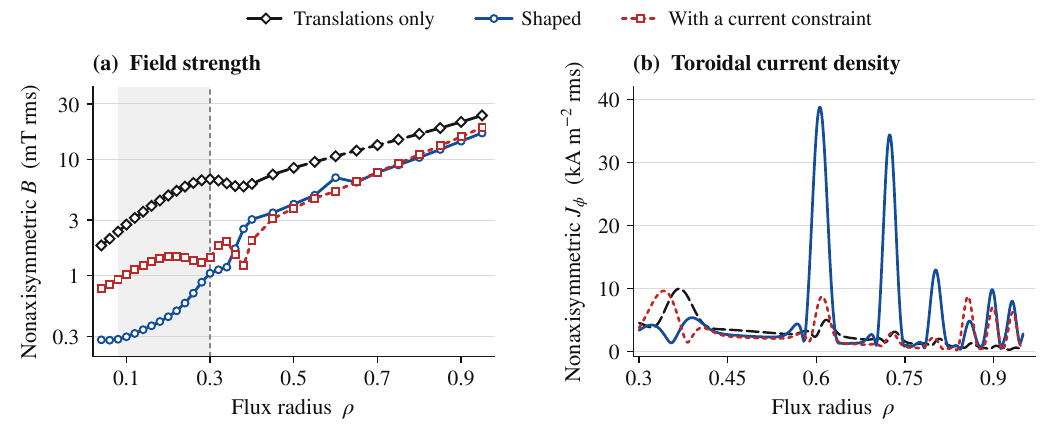}
\caption{Field and current profiles at the same $\aminus$ target on the 801-node grid. (a) Surface rms in Boozer angles, with the core band shaded. (b) Toroidally varying part of $J_\phi$ in geometric angles on the stored outer layers. The vertical scales and angular coordinates differ. The alternative with a current constraint reduces the largest peaks but gives a smaller gain in core field quality.}
\label{fig:tradeoff}
\end{figure}

On each stored layer we subtract the toroidal mean of the toroidal current density $J_\phi$ at fixed \emph{geometric} poloidal angle and take the angular rms of the remainder. Figure~\ref{fig:tradeoff} compares this diagnostic with the field-strength error. On the 801-node grid, the maximum over $0.30\le\rho\le0.95$ rises from $9.98$ to $38.8$ kA\,m$^{-2}$. The strongest peak for the shaped case occurs near $\rho=0.61$, where the recorded safety factor is close to unity.

The size of the peaks is resolution sensitive. On the 301-node grid the corresponding maxima are $5.83$ and $23.7$ kA\,m$^{-2}$. These calculations cannot determine the limiting current structure at a rational surface~\cite{current}. An alternative boundary chosen with a linear current constraint brings the maximum down to $9.64$ kA\,m$^{-2}$ on the 801-node grid. Its core rms of $1.34$ mT and gain of $3.94$ miss the design targets of $1.30$ mT and a fourfold reduction. This trade-off illustrates why a field-strength objective alone is insufficient for boundary selection.

\subsection{A test using the signed spectrum}\label{sec:diagnostic}

Agreement of two scalar rms values can conceal disagreement of the underlying harmonics. For the boundary actually used in a finite calculation, let $z$ collect the signed core coefficients at $n=3$, $0\le m\le8$, with square roots of the angular and flux weights included. Let $z_i$ be the corresponding response of the $i$th linear model to the actual fundamental boundary coefficients. We keep the translations fixed at their applied values. A direct test of the response family is the distance
\begin{equation}
   \delta_B=\min_{\lambda_i\ge0,\;\sum_i\lambda_i=1}
     \left\| z-\sum_i\lambda_i z_i\right\|_2 .
   \label{distance}
\end{equation}
Any unit vector $v$ in the signed data space gives the lower bound
$\delta_B\ge\min_i v^T(z-z_i)$. On the 801-node grid, the unit residual relative to the 601-node linear model attains equality in both comparisons. The distances are $201\,\mu$T for translations alone and $78\,\mu$T after shaping. Thus neither spectrum is reproduced by any mixture, even if the mixture can be chosen separately for each boundary.

For a test with uncertain inputs one would compare $\delta_B$ with an independently justified tolerance in the same norm. Nonlinear response, changes in resolution, and errors in the representation of the reference could all contribute to the distances found here. These two values do not provide a uniform tolerance for new designs.

The converse inference, from sparse radial observations to a necessary field error, also requires care. For example, in a conditional analytic continuation calculation the twelve core radii alone admit a radial profile with the same prescribed axis, zero signal at the sampled core radii, and a smaller analytic norm than a fit to the field. If both fields must also match the signed spectrum at $\rho=0.06$, suppressing the sampled core signal requires a much larger analytic norm than fitting it. Much of the distinction comes from radial interpolation alone. The test and its dependence on regularity are given in \supp{sec:samples}.

\section{Implications for fusion design}\label{sec:end}

\subsection{Choosing an axis and allocating boundary motion}

QSR identifies an obstruction to exact strong quasisymmetry. The penalty calculation asks what the equilibrium equations require of a specific observable when the axis moves. For a circular reference satisfying the rank conditions, Eq.~\eqref{null} gives a starting direction for a search over axes. For a unit direction $\hat d$ with positive cost and a tube rms budget $B_{\rm tol}$, Eq.~\eqref{metric} gives the amplitude limit in the projected cubic model,
\[
 |\mathbf a|_{\max}(\hat d)=
 \frac{\Rax B_{\rm tol}}{\Bax\sqrt{\hat d^{\,T}Q_R\hat d}} .
\]
The four local derivatives suffice to select the limiting direction as $R\to0$. Evaluating the amplitude at a specified radius requires the full matrix $Q_R$. If the two terms in Eq.~\eqref{geometricdrive} cancel, the leading cost falls by one power of the observation radius. The width in Eq.~\eqref{angle} describes how rapidly this benefit is lost as the axis direction changes. Transferring the limit to a finite displacement requires control of both corrections in Eq.~\eqref{correction}.

For the three-period example, the local direction attains 99.07\% of the maximum axis amplitude in the constrained linear family. The local choice of direction uses no boundary response matrices. A practical search could start in that direction, vary the angle and reoptimize the boundary at each trial amplitude. Imposing an outer-band constraint during this search prevents a reduction in core error at the expense of an unacceptable outer field. The resulting angular interval describes freedom to redesign the boundary. Tolerances for errors in a chosen coil set require its own sensitivity calculation~\cite{shape}.

\subsection{When does an exclusion survive model error?}

The reflected 10 mm target illustrates how to turn a field budget into a test of the required model accuracy. Suppose every design under consideration has a representative in the linear model at the same target, with the boundary limit respected. For a common shape required to work across a family, the representative must also be common. Let $L$ be a lower bound on the minimum outer rms in this relaxed model. If the corresponding outer spectra differ by at most $\epsilon$ in the same weighted norm, uniformly over controls and responses, then
\[
    \inf_{\rm designs}\ \sup_{\rm responses}\RMS_o
       \ \ge\ [L-\epsilon]_+ .
\]
Indeed, the reverse triangle inequality holds for each response, hence also after taking the supremum and then the infimum. The same argument applies to one specified response. Extra orthogonal harmonics in the field being tested can only strengthen this lower bound.

With the 29 mm boundary limit, the common-shape lower bound exceeds 10.36 mT. An error bound of 0.86 mT would therefore suffice to preserve exclusion at 9.50 mT for that family. The seven separate optimizations in Sec.~\ref{sec:design} give a smaller sufficient allowance of 0.58 mT if the applicable model is one of the seven but its identity is unknown. This latter argument does not cover arbitrary interior mixtures. Neither allowance is an estimate of the actual error. The finite calculations permit additional boundary motion, and the two signed discrepancies in Sec.~\ref{sec:diagnostic} concern the core at particular applied inputs. They cannot justify a uniform outer-band bound.

\subsection{From a field target to confinement}

At the selected axis, the shaped equilibrium on the finest grid reduces the core rms by a factor of 8.71. The residual of 0.606 mT still exceeds the 0.60 mT linear design level. A simultaneous increase in the toroidally varying current density gives a separate reason to revisit the boundary. Before carrying such a candidate into a reactor study, the equilibrium calculation should include a self-consistent bootstrap current and a stability assessment. Optimization with bootstrap-current consistency and energetic-particle confinement has been demonstrated for quasisymmetric stellarators~\cite{bootstrap}.

A device study must also restrict the controls to fields attainable with coils. Calculations with explicit electromagnetic coils~\cite{wechsung} and simultaneous optimization of coils and fixed-boundary equilibria~\cite{jorge} provide ways to address this step. The distinction between QA and the broader condition of omnigenity~\cite{Cary,LC} further limits what a QA penalty alone can say about particle orbits. If alpha-particle retention is the objective, direct fast-ion calculations~\cite{fast} should test the shortlisted configurations. The present result supplies a criterion for choosing and rejecting axis targets under stated magnetic constraints. It gives no quantitative prediction of fusion power or confinement time.

\section*{Supplementary material}
The supplementary material derives the local equations and the radius laws, describes the bounds for continuous mixtures of boundary responses, and gives the finite-displacement and radial-sampling estimates.

\section*{Data availability}
The numerical inputs, spectra, current profiles, figure data, and verification programs used here are collected in the
\href{https://github.com/HengyuLi-Ozaki-lab/quasisymmetry-rigidity-theorem/tree/penalty-paper/penalty}{accompanying computational archive}.
Verification starts from the deposited numerical records. It does not repeat the equilibrium solves.

\section*{Use of computational tools}
OpenAI Codex assisted with derivations, software implementation and testing, figure preparation, and drafting and editing the manuscript.

\clearpage
\bibliographystyle{unsrtnat}
\bibliography{references}

\begin{thebibliography}{40}
\providecommand{\natexlab}[1]{#1}
\providecommand{\url}[1]{\texttt{#1}}
\expandafter\ifx\csname urlstyle\endcsname\relax
  \providecommand{\doi}[1]{doi: #1}\else
  \providecommand{\doi}{doi: \begingroup \urlstyle{rm}\Url}\fi

\bibitem[{Li Hengyu}(2026)]{qsr}
{Li Hengyu}.
\newblock {Quasisymmetry Rigidity Theorem: From strong quasisymmetry to
  axisymmetry in toroidal magnetohydrostatic equilibria}.
\newblock \href{https://arxiv.org/abs/2612.27180}{arXiv:2612.27180} (v1), 2026.

\bibitem[Burby et~al.(2020)Burby, Kallinikos, and MacKay]{bkm}
J.~W. Burby, N.~Kallinikos, and R.~S. MacKay.
\newblock Some mathematics for quasi-symmetry.
\newblock \emph{J. Math. Phys.}, 61:\penalty0 093503, 2020.
\newblock \doi{10.1063/1.5142487}.

\bibitem[Rodr{\'i}guez et~al.(2020)Rodr{\'i}guez, Helander, and
  Bhattacharjee]{rhb}
E.~Rodr{\'i}guez, P.~Helander, and A.~Bhattacharjee.
\newblock Necessary and sufficient conditions for quasisymmetry.
\newblock \emph{Phys. Plasmas}, 27:\penalty0 062501, 2020.
\newblock \doi{10.1063/5.0008551}.

\bibitem[Burby et~al.(2025)Burby, Kallinikos, MacKay, Perrella, and
  Pfefferl{\'e}]{BKMPP}
J.~W. Burby, N.~Kallinikos, R.~S. MacKay, D.~Perrella, and D.~Pfefferl{\'e}.
\newblock Characterization of admissible quasisymmetries.
\newblock \emph{J. Plasma Phys.}, 91:\penalty0 E33, 2025.
\newblock \doi{10.1017/s0022377824001478}.

\bibitem[Boozer(1981)]{boozer}
A.~H. Boozer.
\newblock Plasma equilibrium with rational magnetic surfaces.
\newblock \emph{Phys. Fluids}, 24:\penalty0 1999--2003, 1981.
\newblock \doi{10.1063/1.863297}.

\bibitem[Boozer(1983)]{Boozer83}
A.~H. Boozer.
\newblock Transport and isomorphic equilibria.
\newblock \emph{Phys. Fluids}, 26:\penalty0 496--499, 1983.
\newblock \doi{10.1063/1.864166}.

\bibitem[Garren and Boozer(1991{\natexlab{a}})]{gb}
D.~A. Garren and A.~H. Boozer.
\newblock Existence of quasihelically symmetric stellarators.
\newblock \emph{Phys. Fluids B}, 3:\penalty0 2822--2834, 1991{\natexlab{a}}.
\newblock \doi{10.1063/1.859916}.

\bibitem[N{\"u}hrenberg and Zille(1988)]{NZ}
J.~N{\"u}hrenberg and R.~Zille.
\newblock Quasi-helically symmetric toroidal stellarators.
\newblock \emph{Phys. Lett. A}, 129:\penalty0 113--117, 1988.
\newblock \doi{10.1016/0375-9601(88)90080-1}.

\bibitem[Landreman and Paul(2022)]{lp}
M.~Landreman and E.~Paul.
\newblock Magnetic fields with precise quasisymmetry for plasma confinement.
\newblock \emph{Phys. Rev. Lett.}, 128:\penalty0 035001, 2022.
\newblock \doi{10.1103/PhysRevLett.128.035001}.

\bibitem[Schuett and Henneberg(2025)]{compact}
T.~M. Schuett and S.~A. Henneberg.
\newblock Optimization of compact quasi-axisymmetric stellarators.
\newblock \emph{Plasma Phys. Control. Fusion}, 67:\penalty0 065024, 2025.
\newblock \doi{10.1088/1361-6587/add598}.

\bibitem[Rodr{\'i}guez et~al.(2022)Rodr{\'i}guez, Paul, and
  Bhattacharjee]{metrics}
E.~Rodr{\'i}guez, E.~J. Paul, and A.~Bhattacharjee.
\newblock Measures of quasisymmetry for stellarators.
\newblock \emph{J. Plasma Phys.}, 88:\penalty0 905880109, 2022.
\newblock \doi{10.1017/S0022377821001331}.

\bibitem[Helander and Simakov(2008)]{helander}
P.~Helander and A.~N. Simakov.
\newblock Intrinsic ambipolarity and rotation in stellarators.
\newblock \emph{Phys. Rev. Lett.}, 101:\penalty0 145003, 2008.
\newblock \doi{10.1103/physrevlett.101.145003}.

\bibitem[Calvo et~al.(2014)Calvo, Parra, Alonso, and Velasco]{calvo}
I.~Calvo, F.~I. Parra, J.~A. Alonso, and J.~L. Velasco.
\newblock Optimizing stellarators for large flows.
\newblock \emph{Plasma Phys. Control. Fusion}, 56:\penalty0 094003, 2014.
\newblock \doi{10.1088/0741-3335/56/9/094003}.

\bibitem[Calvo et~al.(2015)Calvo, Parra, Velasco, and Alonso]{large}
I.~Calvo, F.~I. Parra, J.~L. Velasco, and J.~A. Alonso.
\newblock Flow damping in stellarators close to quasisymmetry.
\newblock \emph{Plasma Phys. Control. Fusion}, 57:\penalty0 014014, 2015.
\newblock \doi{10.1088/0741-3335/57/1/014014}.

\bibitem[Garren and Boozer(1991{\natexlab{b}})]{GBA}
D.~A. Garren and A.~H. Boozer.
\newblock Magnetic field strength of toroidal plasma equilibria.
\newblock \emph{Phys. Fluids B}, 3:\penalty0 2805--2821, 1991{\natexlab{b}}.
\newblock \doi{10.1063/1.859915}.

\bibitem[Landreman and Sengupta(2018)]{LSI}
M.~Landreman and W.~Sengupta.
\newblock Direct construction of optimized stellarator shapes. {Part 1}.
  {Theory} in cylindrical coordinates.
\newblock \emph{J. Plasma Phys.}, 84:\penalty0 905840616, 2018.
\newblock \doi{10.1017/s0022377818001289}.

\bibitem[Landreman et~al.(2019)Landreman, Sengupta, and Plunk]{LSPII}
M.~Landreman, W.~Sengupta, and G.~G. Plunk.
\newblock Direct construction of optimized stellarator shapes. {Part 2}.
  {Numerical} quasisymmetric solutions.
\newblock \emph{J. Plasma Phys.}, 85:\penalty0 905850103, 2019.
\newblock \doi{10.1017/s0022377818001344}.

\bibitem[Landreman and Sengupta(2019)]{ls}
M.~Landreman and W.~Sengupta.
\newblock Constructing stellarators with quasisymmetry to high order.
\newblock \emph{J. Plasma Phys.}, 85:\penalty0 815850601, 2019.
\newblock \doi{10.1017/S0022377819000783}.

\bibitem[Jorge et~al.(2020)Jorge, Sengupta, and Landreman]{direct}
R.~Jorge, W.~Sengupta, and M.~Landreman.
\newblock Construction of quasisymmetric stellarators using a direct coordinate
  approach.
\newblock \emph{Nucl. Fusion}, 60:\penalty0 076021, 2020.
\newblock \doi{10.1088/1741-4326/ab90ca}.

\bibitem[Landreman(2019)]{fit}
M.~Landreman.
\newblock Optimized quasisymmetric stellarators are consistent with the
  {Garren--Boozer} construction.
\newblock \emph{Plasma Phys. Control. Fusion}, 61:\penalty0 075001, 2019.
\newblock \doi{10.1088/1361-6587/ab19f6}.

\bibitem[Landreman(2022)]{map}
M.~Landreman.
\newblock Mapping the space of quasisymmetric stellarators using optimized
  near-axis expansion.
\newblock \emph{J. Plasma Phys.}, 88:\penalty0 905880616, 2022.
\newblock \doi{10.1017/s0022377822001258}.

\bibitem[Plunk and Helander(2018)]{ph}
G.~G. Plunk and P.~Helander.
\newblock Quasi-axisymmetric magnetic fields: weakly non-axisymmetric case in a
  vacuum.
\newblock \emph{J. Plasma Phys.}, 84:\penalty0 905840205, 2018.
\newblock \doi{10.1017/S0022377818000259}.

\bibitem[Plunk(2020)]{plunk}
G.~G. Plunk.
\newblock Perturbing an axisymmetric magnetic equilibrium to obtain a
  quasi-axisymmetric stellarator.
\newblock \emph{J. Plasma Phys.}, 86:\penalty0 905860409, 2020.
\newblock \doi{10.1017/S0022377820000902}.

\bibitem[Dai et~al.(2026)Dai, Zhang, and Wu]{dzw}
X.~Dai, H.~Zhang, and T.~Wu.
\newblock Local nonlinear rigidity of quasi-axisymmetric magnetohydrostatic
  equilibria near a circular axis.
\newblock \href{https://arxiv.org/abs/2612.03976v1}{arXiv:2612.03976v1}, 2026.

\bibitem[{TASK}()]{task}
{TASK}.
\newblock {User Manual of the TASK Code}.
\newblock
  \href{https://bpsi.nucleng.kyoto-u.ac.jp/TASK/task-2407/task-e.pdf}{Sec.~1.2,
  module structure}, 2021.

\bibitem[Hirshman and Whitson(1983)]{hw}
S.~P. Hirshman and J.~C. Whitson.
\newblock Steepest-descent moment method for three-dimensional
  magnetohydrodynamic equilibria.
\newblock \emph{Phys. Fluids}, 26:\penalty0 3553--3568, 1983.
\newblock \doi{10.1063/1.864116}.

\bibitem[{VMEC++ contributors}(2026)]{vmec}
{VMEC++ contributors}.
\newblock {VMEC++}.
\newblock \href{https://pypi.org/project/vmecpp/0.9.4/}{Version 0.9.4},
  software, 2026.

\bibitem[Panici et~al.(2023)Panici, Conlin, Dudt, Unalmis, and Kolemen]{desc}
D.~Panici, R.~Conlin, D.~W. Dudt, K.~Unalmis, and E.~Kolemen.
\newblock The {DESC} stellarator code suite. {Part 1}. {Quick} and accurate
  equilibria computations.
\newblock \emph{J. Plasma Phys.}, 89:\penalty0 955890303, 2023.
\newblock \doi{10.1017/S0022377823000272}.
\newblock \href{https://pypi.org/project/desc-opt/0.17.4/}{DESC version
  0.17.4}.

\bibitem[Rodr{\'i}guez and Bhattacharjee(2021)]{current}
E.~Rodr{\'i}guez and A.~Bhattacharjee.
\newblock Islands and current singularities in quasisymmetric toroidal plasmas.
\newblock \emph{Phys. Plasmas}, 28:\penalty0 092506, 2021.
\newblock \doi{10.1063/5.0057186}.

\bibitem[Landreman and Paul(2018)]{shape}
M.~Landreman and E.~Paul.
\newblock Computing local sensitivity and tolerances for stellarator physics
  properties using shape gradients.
\newblock \emph{Nucl. Fusion}, 58:\penalty0 076023, 2018.
\newblock \doi{10.1088/1741-4326/aac197}.

\bibitem[Landreman et~al.(2022)Landreman, Buller, and Drevlak]{bootstrap}
M.~Landreman, S.~Buller, and M.~Drevlak.
\newblock Optimization of quasi-symmetric stellarators with self-consistent
  bootstrap current and energetic particle confinement.
\newblock \emph{Phys. Plasmas}, 29:\penalty0 082501, 2022.
\newblock \doi{10.1063/5.0098166}.

\bibitem[Wechsung et~al.(2022)Wechsung, Landreman, Giuliani, Cerfon, and
  Stadler]{wechsung}
F.~Wechsung, M.~Landreman, A.~Giuliani, A.~Cerfon, and G.~Stadler.
\newblock Precise stellarator quasi-symmetry can be achieved with
  electromagnetic coils.
\newblock \emph{Proc. Natl. Acad. Sci. U.S.A.}, 119:\penalty0 e2202084119,
  2022.
\newblock \doi{10.1073/pnas.2202084119}.

\bibitem[Jorge et~al.(2023)Jorge, Goodman, Landreman, Rodrigues, and
  Wechsung]{jorge}
R.~Jorge, A.~Goodman, M.~Landreman, J.~Rodrigues, and F.~Wechsung.
\newblock Single-stage stellarator optimization: combining coils with fixed
  boundary equilibria.
\newblock \emph{Plasma Phys. Control. Fusion}, 65:\penalty0 074003, 2023.
\newblock \doi{10.1088/1361-6587/acd957}.

\bibitem[Cary and Shasharina(1997)]{Cary}
J.~R. Cary and S.~G. Shasharina.
\newblock Omnigenity and quasihelicity in helical plasma confinement systems.
\newblock \emph{Phys. Plasmas}, 4:\penalty0 3323--3333, 1997.
\newblock \doi{10.1063/1.872473}.

\bibitem[Landreman and Catto(2012)]{LC}
M.~Landreman and P.~J. Catto.
\newblock Omnigenity as generalized quasisymmetry.
\newblock \emph{Phys. Plasmas}, 19:\penalty0 056103, 2012.
\newblock \doi{10.1063/1.3693187}.

\bibitem[Bindel et~al.(2023)Bindel, Landreman, and Padidar]{fast}
D.~Bindel, M.~Landreman, and M.~Padidar.
\newblock Direct optimization of fast-ion confinement in stellarators.
\newblock \emph{Plasma Phys. Control. Fusion}, 65:\penalty0 065012, 2023.
\newblock \doi{10.1088/1361-6587/acd141}.

\bibitem[{booz\_xform contributors}(2026)]{booz}
{booz\_xform contributors}.
\newblock {booz\_xform}.
\newblock \href{https://pypi.org/project/booz-xform/0.1.0/}{Version 0.1.0},
  software, 2026.

\bibitem[Ruth et~al.(2025)Ruth, Jorge, and Bindel]{ruth}
M.~Ruth, R.~Jorge, and D.~Bindel.
\newblock High-order magnetic near-axis expansion: ill-posedness and
  regularisation.
\newblock \emph{J. Plasma Phys.}, 91:\penalty0 E73, 2025.
\newblock \doi{10.1017/S0022377825000388}.

\bibitem[Demanet and Townsend(2019)]{dt}
L.~Demanet and A.~Townsend.
\newblock Stable extrapolation of analytic functions.
\newblock \emph{Found. Comput. Math.}, 19:\penalty0 297--331, 2019.
\newblock \doi{10.1007/s10208-018-9384-1}.

\bibitem[Grabovsky and Hovsepyan(2020)]{gh}
Y.~Grabovsky and N.~Hovsepyan.
\newblock Explicit power laws in analytic continuation problems via reproducing
  kernel {Hilbert} spaces.
\newblock \emph{Inverse Problems}, 36:\penalty0 035001, 2020.
\newblock \doi{10.1088/1361-6420/ab5314}.
\newblock Numbering follows
  \href{https://arxiv.org/abs/1907.13325v2}{arXiv:1907.13325v2}.

\end{thebibliography}
\clearpage
\setlength{\abovedisplayskip}{7pt plus 2pt minus 3pt}
\setlength{\belowdisplayskip}{7pt plus 2pt minus 3pt}
\setcounter{section}{0}
\setcounter{equation}{0}
\setcounter{figure}{0}
\setcounter{table}{0}
\renewcommand{\thesection}{S\arabic{section}}
\renewcommand{\theequation}{S\arabic{equation}}
\renewcommand{\thefigure}{S\arabic{figure}}
\renewcommand{\thetable}{S\arabic{table}}
\renewcommand{\theHsection}{supp.\arabic{section}}
\renewcommand{\theHequation}{supp.\arabic{equation}}
\renewcommand{\theHfigure}{supp.\arabic{figure}}
\renewcommand{\theHtable}{supp.\arabic{table}}
\pdfbookmark[0]{Supplementary material}{supplementstart}
\begin{center}
 \large\bfseries Supplementary material\\[4pt]
 \normalsize From Quasisymmetry Rigidity to a Penalty Theory for Magnetic-Axis Design
\end{center}
\noindent
Section~\ref{sec:proof} derives the two principal costs directly from the three compatibility equations.
Sections~\ref{sec:hull} and \ref{sec:grids} give the design calculation and the tests on finite equilibria.
Section~\ref{sec:geometryproof} gives the curvature and torsion formula. Section~\ref{sec:finite} obtains the three equations and bounds their residual.
Sections~\ref{sec:tube}--\ref{sec:samples} treat higher radial orders and incomplete radial observations.

\section{Radial moments and the two principal costs}\label{sec:proof}

\subsection{Orthogonal radial profiles}

The order of the ten scalar entries of $y$ in Eq.~\eqref{rows} is
$0,11c,11s,20,22c,22s,31c,31s,33c,33s$, with $c,s$ denoting the two real components.
For two entries in the same angular channel $m$, with radial powers $j$ and $k$, the Gram entry is $2w_m R^{j+k}/(j+k+2)$, where $w_0=1/2$ and $w_m=1/4$ for each component with $m>0$. All cross-channel entries vanish. The matrix is positive definite on a tube of nonzero radius. Minimizing the quadratic objective gives
\[
 y_{\rm opt}=-G_R^{-1}H^T S_R^{-1} Dd,\qquad S_R=HG_R^{-1}H^T .
\]
With a residual $e$ replace $Dd$ by $Dd-e$. The reverse triangle inequality, followed by integration of the remainder bound, gives Eq.~\eqref{correction}.

The variable $x=(r/R)^2$ has unit weight on $[0,1]$. Completing the square in the two channels with more than one radial order gives
\begin{align}
 E_R(f^{(3)})^2={}&
 \frac12\left(y_0+\frac{R^2}{2}y_{20}\right)^2
 +\frac{R^4}{24}y_{20}^2+\frac{R^4}{12}|y_{22}|^2 \notag\\
 &+\frac{R^2}{8}\left|y_{11}+\frac{2R^2}{3}y_{31}\right|^2
 +\frac{R^6}{144}|y_{31}|^2+\frac{R^6}{16}|y_{33}|^2 .
 \label{orth}
\end{align}
The two projections correspond to removing a constant from $x$ with weights $1$ and $x$, respectively. Equation~\eqref{orth} shows explicitly how the lower-order coefficients enter the minimization.

\subsection{The direction with cubic cost}

Write $[U]=UU^T$ for a column or block of columns in this subsection. The inverse of the diagonal form in Eq.~\eqref{orth} gives
\begin{align}
 R^6 S_R={}&144[H_{31}-2R^2H_{11}/3]+16[H_{33}]
       +R^2\big(24[H_{20}-R^2H_0/2]+12[H_{22}]\big)\notag\\
       &+8R^4[H_{11}]+2R^6[H_0].
 \label{dualform}
\end{align}
Let $U_3=144[H_{31}]+16[H_{33}]$ and
$\mathcal H=24+12|H_{22}^Tw_*|^2$. The constant part $U_3$ is positive definite on the cubic plane. In the remaining direction, $w_*^T(R^6S_R)w_*=\mathcal H R^2+O(R^4)$ and the mixed block is $O(R^2)$. In an orthonormal basis ending in $w_*/|w_*|$, the scalar Schur complement is $\mathcal H R^2/|w_*|^2+O(R^4)$. Thus
\[
 S_R^{-1}=R^4w_*w_*^T/\mathcal H+O(R^6),\qquad
 Q_R=R^4 b_2b_2^T/\mathcal H+O(R^6).
\]
As $Dt$ lies in the cubic plane, inverting the block on that plane gives
\[
 t^TQ_Rt=R^6(Dt)^TU_3^+(Dt)+O(R^8),\qquad
 c_2=\frac{|b_2|}{\sqrt{\mathcal H}},\qquad c_3=\sqrt{(Dt)^TU_3^+(Dt)} ,
\]
where $+$ denotes the Moore--Penrose inverse. Both constants are positive under the stated ranks. In the orthonormal basis $(b_2/|b_2|,t)$ the off-diagonal entry of $Q_R$ is $O(R^6)$. Its effect on the smaller eigenvalue is $O(R^8)$, and the angle of the minimizing eigenvector relative to $t$ is $O(R^2)$. These estimates prove Eqs.~\eqref{powers} and \eqref{angle} by substitution. For the 15 MA reference at $n=3$, $c_2\simeq7.41$ and $c_3\simeq6.71$. At leading order an angular error $(c_3/c_2)R\simeq0.91R$ radians increases the minimum rms by a factor $\sqrt{2}$.

These statements take an exact limiting direction when $R\to0$. For any \emph{fixed} rounding of $t$ with nonzero $b_2^Tt_{\rm rounded}$, the quadratic term eventually dominates. The design calculation uses its stored finite decimals, while Fig.~\ref{fig:local}(b) evaluates Eq.~\eqref{metric} along the direction computed from the local rows.

\subsection{One surface, several surfaces, and restricted shaping}

A surface observation can cancel exactly in the cubic model. At a single positive $r$, cancellation requires $y_{22}=y_{33}=0$, $y_0=-r^2y_{20}$, and $y_{11}=-r^2y_{31}$. It is possible precisely when
\[
  -Dd\ \in\ \operatorname{range}[H_{20}-r^2H_0,\ H_{31}-r^2H_{11}] .
\]
The matrix is invertible at sufficiently small $r$ by hypothesis. At a zero of its determinant the direction matters. In the central example the matrix loses rank near $r=0.118$.
Two distinct positive radii suffice to recover all ten coefficients of a cubic signal. Higher powers remove this uniqueness.

More generally, let $F$ give the weighted observations at all radii, $y_p$ solve $Hy_p=-Dd$, and let the columns of $V$ span $\ker H$. Without other restrictions the minimum is the length of the component of $Fy_p$ orthogonal to the range of $FV$. For a common free vector in a nonempty compact convex set $K$ the exact formula is
\[
 \min_{u\in K}\norm{Fy_p+FVu}_2
 =\max_{\norm v_2\le1}\left(v^TFy_p-h_K(-V^TF^Tv)\right),
 \qquad h_K(z)=\max_{u\in K}z^Tu .
\]
Every test vector gives a lower bound. The unit direction of the closest point in the convex image attains it by the projection inequality, with $v=0$ sufficient if the origin is feasible. The observation matrices must be stacked before minimizing.

\section{Bounds for boundary shaping over a family of responses}\label{sec:hull}

\subsection{Fields, displacements, and calibration}

Use 10 mm as the length unit and 10 mT as the field unit in this section. Thus the numerical entries of a field response in T/m need no conversion. Put $a=\mathbf a/(10\,{\rm mm})$ and let $u$ be the 26 boundary coefficients. At fixed boundary label $\vartheta$ (increasing downward) the displacement in these units is
\[
 \begin{pmatrix}\Delta R_b\\\Delta Z_b\end{pmatrix}\bigg/(10\,{\rm mm})
 =P_\vartheta(u)\begin{pmatrix}\cos3\phi\\\sin3\phi\end{pmatrix},
 \qquad g(u)=\max_\vartheta\|P_\vartheta(u)\|_2 .
\]
The diagonal entries of $P_\vartheta$ are cosine series of order six, including the two constant translations. The off-diagonal entries are sine series of order six. The matrix norm is its largest singular value. Parseval's identity over $\vartheta$ and $\phi$ gives $\|u\|_2\le2g(u)$, since each scalar coefficient has squared weight at least $1/4$.
The test limits for core, outer band, and boundary are $(T,S,B_b)=(0.060,0.950,2.90)$ in these units.

Each response has two axis rows $C_i$ and weighted core and outer matrices $Y_i,G_i$. The field matrices output 17 real coefficients per surface with the weights of Eq.~\eqref{tube}, extended to eight poloidal pairs. The VMEC++ matrices use $(n_s,m_{\rm pol},n_{\rm tor})=(201,14,1),(401,16,1),(601,18,1)$. The columns are the $n=3$ responses to single boundary coefficients divided by the imposed step, respectively 1, 2, and 2 mm. The DESC matrices have $(L,M)=(20,10),(28,14),(36,18),(44,22)$. The last uses direct differentiation of the spectral response. We take the supplied matrices as numerical inputs. Equal weights on the model indices are not assumed.

For nonnegative $\lambda_i$ summing to one, mix each matrix with these weights. Partition $C(\lambda)=[A(\lambda),F(\lambda)]$ into translation and shape blocks, reordering coordinates here for clarity. The axis constraint gives
\begin{equation}
     u_\lambda=(A(\lambda)^{-1}(a-F(\lambda)x),x)=L_\lambda(a,x).
     \label{calib}
\end{equation}
The common $x$ is chosen before the model is specified. The translations depend on that model. Mixing the already calibrated responses would describe a different problem.

\subsection{A finite sufficient test for all mixtures}

For a pair of indices let $\Delta_{ij}$ be the symmetric polarization of $\det A$, so that
$\Delta_{ii}=\det A_i$ and $2\Delta_{ij}=\det(A_i+A_j)-\det A_i-\det A_j$.
Set $q_i=a-F_i x$. Since the adjugate is linear for two by two matrices, define
\[
 N_{ij}=\tfrac12\big(\operatorname{adj}(A_i)q_j+\operatorname{adj}(A_j)q_i\big),
 \qquad u_{ij}=(N_{ij}/\Delta_{ij},x).
\]
All 28 values $\Delta_{ij}$ are strictly positive in the supplied data. Equation~\eqref{calib} is a convex combination of $u_{ij}$ with weights proportional to $\lambda_i\lambda_j\Delta_{ij}$ over ordered pairs. A peak bound on every pair therefore suffices. To check $g(u_{ij})<B_b$ over the full angle range we test positivity of the first leading principal minor and the determinant of $B_b^2 I-P_\vartheta^T P_\vartheta$. Both are polynomials in $\cos\vartheta$ because the off-diagonal entries of $P_\vartheta$ have a common factor $\sin\vartheta$. Positive Bernstein coefficients on a subdivision of $[-1,1]$ certify positivity.

For the core the analogous combinations are over triples, with vectors
\begin{equation}
 v_{ijk}=
 \frac{\Delta_{ij}Y_k u_{ij}+\Delta_{ik}Y_j u_{ik}+\Delta_{jk}Y_i u_{jk}}
      {\Delta_{ij}+\Delta_{ik}+\Delta_{jk}} .
 \label{triples}
\end{equation}
Indeed, take weights proportional to $\lambda_i\lambda_j\lambda_k$ times the denominator and sum over ordered triples. Symmetry reduces the checks to 84 triples with repetition. The outer calculation replaces $Y$ by $G$. Upper bounds on the norms of all these vectors suffice by convexity. They need not be necessary.

\subsection{Lower bounds from supporting planes}

Write $L_i$ for the vertex map in Eq.~\eqref{calib}. Each unit-ball vector $v$ gives the linear lower support $v^T Y_i L_i$ of the core norm, and likewise for the outer norm. For the peak take $p^T P_\vartheta(L_i(\cdot))q$ with two unit vectors $p,q$ and any label $\vartheta$. Add such supports with nonnegative multipliers of total masses $\alpha,\beta,\gamma$, respectively. Denote the resulting row by $(l_a,l_x)$. For every feasible pair,
\begin{equation}
 l_a a\le \alpha T+\beta S+B_b\big(\gamma+2\|l_x\|_2\big).
 \label{plane}
\end{equation}
The last allowance follows from $\|x\|\le2B_b$ and permits imperfect stationarity in the numerical search. At fixed $a$, solve this inequality for $T$ when $\alpha>0$ or for $S$ when $\beta>0$. An omitted constraint has zero multiplier. In particular, the exclusion of $\aplus$ uses $\alpha=0$, while its core-only comparison uses $\beta=0$.

For the archived decimal matrices and directions these checks use rational arithmetic. Test vectors for field norms are normalized with upper bounds on their lengths. For peak supports, pairs of integers $(p,q)$ specify exact points $((p^2-q^2)/(p^2+q^2),2pq/(p^2+q^2))$ on the unit circle. This construction supplies the sines and cosines used in the linear functional. The optimization algorithm supplies candidate controls and multipliers. Acceptance depends only on the inequalities.

\subsection{Comparison with the best axis direction}\label{sec:best}

At fixed budgets, feasible points and their negatives give an inner polygon $K_{\rm in}$. Their normalized supporting planes from Eq.~\eqref{plane} and the opposite planes give an outer polygon $K_{\rm out}$. For the inner polygon shown in Fig.~\ref{fig:region}(a) we used 24 points and their negatives. To bound the relative error on an entire sector, let $z$ run along a chord joining two adjacent points. If the associated normalized rows are $l_1,l_2$, the ratio of the outer to inner radial distances is no greater than $1/\max(l_1z,l_2z)$. The minimum of the denominator occurs at an endpoint or where the two linear functions coincide. The resulting maximum ratio over all chords is below $1.00651$.

Let $L(t)$ be the maximum physical amplitude in the direction used for $\aminus$ and $L_{\max}$ the largest amplitude over \emph{all} directions. The nominal ray intersects the inner and outer polygons at distances bounding $L(t)$. For the global comparison a convex norm has a maximum at a vertex of a bounded polygon. With lengths restored in mm,
\begin{equation}
  \max_{v\in{\rm vert}(K_{\rm in})}|v|
  \ \le L_{\max}\le\
  \max_{v\in{\rm vert}(K_{\rm out})}|v|.
 \label{polygon}
\end{equation}
The outer polygon is bounded since two independent normals occur with both signs. Compute its vertices by intersecting every pair of nonparallel lines and retaining points satisfying every inequality. Add five more controls and supports successively along the current farthest outer vertex, keeping the budgets unchanged. This gives
\[
 \begin{aligned}
 10.1585 &< L(t)/{\rm mm} < 10.1587,\\
 10.2537 &< L_{\max}/{\rm mm} < 10.2538,\\
 0.99071 &< L(t)/L_{\max} < 0.99074 .
 \end{aligned}
\]
For the reflected ray an additional support and feasible point give $2.7759<L(t_{\rm refl})/{\rm mm}<2.7761$. The ratios use unrounded enclosures. The calculations use the stored decimal direction. Its normalized distance from the limiting direction is less than $10^{-14}$ by interval evaluation of Eq.~\eqref{null}. The inner polygon contains a centered disk of radius 2.62 mm, by the minimum distance to its chords. The reciprocal length is a norm on directions extended by homogeneity. Its change under rounding is therefore less than $10^{-14}/(2.62\,{\rm mm})$ by the triangle inequality, leaving every displayed bound unchanged.

To find the angular range at 10 mm, add four feasible points and their supports near the intersections with the unit circle in the scaled coordinates. By symmetry we need only $a_R\ge0$. Parametrize that semicircle by $q(u)=(1-u^2,2u)/(1+u^2)$ for $-1\le u\le1$. Each half-plane $l\cdot q\le1$ gives the quadratic inequality
\[
 (1+l_R)u^2-2l_Zu+1-l_R\ge0 .
\]
On the sufficient interval of angles in Sec.~\ref{sec:design}, every inequality for the convex hull of feasible points holds. Outside the necessary interval, four subintervals suffice, each violating at least one outer inequality throughout. It suffices to check the two endpoints and any interior stationary point of each quadratic. We enclose the angle $2\arctan u$ at the rational endpoints by alternating series.

An independent numerical implementation evaluates the homogeneous mixture polynomials by finite differences and obtains the outer radius as the reciprocal inradius of the polar polygon. The additional supports refine the global length comparison. The coarser certified polygon is retained in Fig.~\ref{fig:region}(a).

\section{Numerical records and tests on finite equilibria}\label{sec:grids}

\subsection{Reference boundary and profiles}

In metres, the unperturbed boundary is
\[
 R_b^{(0)}(\vartheta)=6.2+2.0\cos(\vartheta+0.33\sin\vartheta),
 \qquad Z_b^{(0)}(\vartheta)=-3.4\sin\vartheta .
\]
The boundary label $\vartheta$ increases downward from the outboard midplane, as in Sec.~\ref{sec:hull}. The midplane radii are 4.2 and 8.2 m. At the top, $R_{\rm top}=6.2-2.0\sin(0.33)$ in metres, so the geometric triangularity is $\sin(0.33)$.

At each radial resolution the VMEC++ calculations use common tables of pressure and enclosed toroidal current versus $\rho^2$. The pressure vanishes at the boundary. The reference scales in Eq.~\eqref{flux} use the DESC representation at $(L,M)=(36,18)$. The 10 MA variant enters only the local calculations.

\subsection{Boundary, axis, and field strength}

The VMEC++ version is 0.9.4 and the Boozer transform uses \texttt{booz\_xform} version 0.1.0~\cite{vmec,booz}.
The finite calculations have $(n_s,m_{\rm pol},n_{\rm tor})=(301,15,4)$ and $(801,20,4)$ with three field periods. Their Boozer truncation parameters are $(32,8)$. These grids differ in angular as well as radial resolution. Both are distinct from the three grids used to form the linear boundary responses. For the DESC calculation the equilibrium resolution is $(L,M,N)=(28,14,2)$ and the computational grid uses $(56,28,5)$. The main and comparison Boozer truncations are $(24,6)$ and $(32,8)$.

The target mean radius is the reference $\Rax$. The five calibrated degrees of freedom are the mean radius of the boundary, the $n=3$ radial and vertical translations, and the corresponding $n=6$ translations. At each step with five-component axis error $e_k$ solve $J_k h=-e_k$ and update
\[
 J_{k+1}=J_k+(e_{k+1}-e_k-J_k h)h^T/(h^Th).
\]
The stopping criterion for a stored Fourier axis uses the sum of the absolute mean error and, at each positive harmonic, the larger absolute error in its two components. This bounds the pointwise Euclidean error by the triangle inequality. For the 301-node calculations in Fig.~\ref{fig:region}(b) this bound is below $0.13\,\mu$m. With additional mean and second-harmonic translations $(c,u,v)$, the peak displacement is bounded by the fundamental peak plus $|c|+\max(|u|,|v|)$. These checks apply to the respective retained series.

In the VMEC++ spectra the convention is $b_{m,N}\cos(mu-N\zeta)$, $u=-\alpha$. For $m>0$ the two coefficients at $n=3$ in our convention are
\[
 (b_{m,-3}+b_{m,3},\ b_{m,-3}-b_{m,3}),
\]
and the unpaired coefficient is $b_{0,3}$. For the full angular mean square we sum $b_{m,N}^2/2$ over the nonduplicated modes with $N\ne0$. For interpolation on the positive half-grid, first divide each coefficient by $\rho^{\min(m,3)}$, fit a not-a-knot cubic spline in $\rho^2$, then restore the power. No value is extrapolated to the axis. A second implementation solves the spline continuity equations and synthesizes the field on an angular grid before averaging. The DESC data use the real product basis and are evaluated directly at the specified radii. The weights are $1/2$ at $m=0$ and $1/4$ for the other nonaxisymmetric components.

\subsection{Current comparison and model discrepancy}

The toroidal-current profiles in Fig.~\ref{fig:tradeoff} were obtained after alignment at the geometric poloidal angle about the local axis. The 801-node angular sampling uses $384$ poloidal and $48$ toroidal positions. The reported maximum is over the stored radial layers. The current-limited shape was selected separately by controlling the largest layer rms relative to translations alone on two discrete current responses, at 201 and 401 nodes. This auxiliary design used a 1.20 mT linear core limit, a 10 mT outer limit, and a 29 mm boundary limit. The 801-node comparison uses that fixed shape with new translations. The archive verifies the resulting profiles and field spectra. It does not derive the current response from the field-strength matrices.

For Eq.~\eqref{distance}, put $r_i=z-z_i$ using precisely the applied fundamental input. For $j$ the 601-node response, the archived numbers satisfy
\[
 r_j^T(r_i-r_j)\ge0 \quad\text{for every }i,\qquad r_j\ne0 .
\]
The scalar products use the angular and radial weights before taking square roots, so they can be evaluated as rationals. For any mixture the scalar projection along $r_j/\|r_j\|$ is at least $\|r_j\|$, and the vertex $j$ attains it. This proves the two distances for the recorded spectra. An independent numerical check reconstructs the applied displacement from the boundary Fourier series, synthesizes the field on an angular grid, and minimizes the residual on the affine span of each nonempty subset of the seven predictions. It retains the solutions with nonnegative mixture weights. Both minima agree with the rational calculation.

\section{Local curvature and torsion rule}\label{sec:geometryproof}

\subsection{From a geometric perturbation to a field constraint}

Scale the axis by $\Rax$. With a small perturbation parameter $\varepsilon$ its cylindrical graph is
$(1+\varepsilon u_0(\phi))\mathbf e_R+\varepsilon v_0(\phi)\mathbf e_Z$.
Differentiating the curvature $|\mathbf X'\times\mathbf X''|/|\mathbf X'|^3$ and torsion
$(\mathbf X'\times\mathbf X'')\cdot\mathbf X'''/|\mathbf X'\times\mathbf X''|^2$ gives
$-u_0-u_0''$ and $v_0'+v_0'''$, respectively. Substitution of the cosine and sine in Eq.~\eqref{axis} yields Eq.~\eqref{curvature}. A tangential reparametrization has zero first variation on the constant curvature and torsion of the circle.

For clarity, first set $y_0=y_{11}=0$. In the first variation this means that the relative strength increment $v$ in Sec.~\ref{sec:finite} starts in degree two. Take the complex coefficient convention $\Re(\cdot\,e^{in\phi})$ and write $w=in$. In this section only, use $x,y$ for the local radial and vertical coordinates and $u,f,z$ for the radial, azimuthal, and vertical displacements. Define $A_\perp=W_y$, $B_\perp=-W_x$, $R_c=1+x$, and $P=p_2/a$. In the normalization of Eq.~\eqref{localinputs} the reference expansion is
\[
 W=(h x^2+a y^2)/2+(h-k-2P)x^3/6+kxy^2/2+O(4).
\]
Indeed $k=W_{xyy}(0)$, $P=p_{0,W}(0)$, and the linear term in the Grad--Shafranov equation fixes $W_{xxx}(0)$. The pressure transport equation in Eq.~\eqref{res} forces the constant and linear parts of its radial covector $t$ to vanish. Its linear homogeneous operator has eigenvalues $i(n\pm\iota_0)$ on degree one. Consequently $t\nabla W$ starts at degree three.

Suppressing terms of degree three or higher, the transverse components of the covariant equation give
\begin{align}
 f_x&=(f-wu)/R_c-2A_\perp u_x-B_\perp(u_y+z_x),\notag\\
 f_y&=-wz/R_c-A_\perp(u_y+z_x)-2B_\perp z_y .
 \label{partials}
\end{align}
Subtract these components, multiplied by $A_\perp,B_\perp$, from the toroidal equation and use the divergence equation. With $\mathcal G=A_\perp^2 u_x+A_\perp B_\perp(u_y+z_x)+(B_\perp)^2z_y$ this gives
\[
 u=R_c(\mathcal G-v)-wf+O(3),\qquad
 z_y=-u_x-\mathcal G-v+O(3).
\]
Here $v(A_\perp^2+(B_\perp)^2)$ has degree at least four. These relations suffice to check compatibility of the two derivatives in Eq.~\eqref{partials}.

\subsection{Eliminating the last shape coefficient}

Let $U=d_R$, $V=-i d_Z$, $L=1+w^2$, and $T=V+(a-h)U/w$. A numerical subscript now denotes homogeneous degree. Put $v_2=Xx^2+Yxy+Zy^2$. Substitution through degree one in Eq.~\eqref{partials} and equality of the constant mixed derivatives give
\begin{align*}
 f_0&=-U/w,\qquad
 u_1=-wf_1=L U x+w^2 V y,\qquad
 z_1=(2LT-w^2V)x-L U y,\\
 f_2&=\tfrac12 L\{(-wU+2hT)x^2-2(wV+2aU)xy+(wU-2aT)y^2\}.
\end{align*}
The next terms are
\[
 u_2=L\big[(a^2 y^2-h^2x^2)U-2ahTxy\big]-wf_2-v_2,\qquad
 z_2=s x^2-\int_0^y \partial_x u_2(x,y')\dd y'.
\]
The remaining free scalar $s$ is a boundary value for the integration in $y$. Let $r_x x+r_y y$ denote the degree-one part of $\partial_y(f_x)-\partial_x(f_y)$ computed from the right sides of Eq.~\eqref{partials}. The coefficients of $s$ are $2w,2a$ respectively. Since $w\ne0$, the condition on the pair after eliminating $s$ is
\begin{align}
 0=\tfrac12(w r_y-a r_x)
  ={}& L(C_\kappa U+wC_\tau V)
     +(\iota_0^2-n^2+2a\Delta)X
      -w\Delta Y+(\iota_0^2-n^2)Z ,
 \label{mixed}
\end{align}
with the two coefficients in Eq.~\eqref{rule}. This computation uses no fourth derivative of the reference flux function.

At leading order the disk coordinates are $x=e_0r\cos\alpha$, $y=-r\sin\alpha/e_0$, $e_0^2=a/\iota_0$. Because $v$ starts at degree two, multiplying by the reference field strength or changing toroidal angle affects only higher degrees. Thus
\[
 X=(y_{20}+y_{22c})h/\iota_0,\qquad Y=2i y_{22s},\qquad
 Z=(y_{20}-y_{22c})a/\iota_0 .
\]
In particular the sine term has a positive $2i$ in this convention. Equation~\eqref{mixed} becomes
\begin{align}
 K_0 y_{20}+K_c y_{22c}+K_s y_{22s}
 &=C_\kappa\delta\kappa_n-C_\tau\delta\tau_n,\label{rowgeometry}\\
 K_0&=\frac{(3h-a)\iota_0^2-(h+a)n^2}{\iota_0},\qquad
 K_c=\Delta\frac{3\iota_0^2-n^2}{\iota_0},\qquad K_s=2n\Delta .\notag
\end{align}

The three conditions in Eq.~\eqref{rows} are assumed to be the complete elimination of the retained system. On the subspace $y_0=y_{11}=0$, allowing arbitrary cubic coefficients leaves exactly one constraint, since the cubic columns have rank two and $w_*^TH_{20}=1$. Equation~\eqref{rowgeometry} is necessary and nontrivial. If $\Delta\ne0$, $K_s\ne0$, and otherwise nonresonance gives $K_0\ne0$. Thus this equation is the unique constraint up to scale. In particular $K_0\ne0$ in this chart, and
\begin{equation}
 b_2=\frac{n^2-1}{K_0}(C_\kappa,nC_\tau)^T,\qquad
 c_2=\frac{(n^2-1)\sqrt{C_\kappa^2+n^2 C_\tau^2}}
                 {\sqrt{24K_0^2+12(K_c^2+K_s^2)}} .
 \label{cheap}
\end{equation}
The last equality follows from Sec.~\ref{sec:proof}. Although we set two lower orders to zero to obtain the drive, the formula for $c_2$ accounts for their optimal adjustment through Eq.~\eqref{orth}. The full cubic rank and $c_3$ still require higher reference data.

\subsection{A zero-cost direction away from resonance}

The rank test on $D$ is essential. One formal counterexample uses $n=2$, $h=2$, $a=1$, $k=3$ and $p_2=-101/6$.
Here $\iota_0^2=2$ and $C_\tau=0$. The remaining Taylor coefficients, including the two profile slopes, are specified in the accompanying data archive. In the exact cylindrical system set all ten strength coefficients to zero. Appending the vertical axis column to the hidden block leaves its rank unchanged, whereas appending the radial column increases the rank by one. Hence a vertical perturbation can be balanced through cubic order. This is a statement about the linearized local equations. It supplies no finite family of quasisymmetric equilibria.

\section{Derivation from two magnetohydrostatic equilibria}\label{sec:finite}
We now justify Eq.~\eqref{rows} and a bound $\|e\|_2\le\chi$ without differentiating a solution branch.
Use $\Rax$ and $\Bax$ as units and absorb $\mu_0$ into the pressure normalization.
In this section $x,z$ are transverse cylindrical coordinates and $t$ is a scalar covariant variable.
\subsection{A common flux chart}
Let $X_0,X_1$ be regular, consistently oriented disk charts for two smooth ideal
isotropic magnetohydrostatic equilibria satisfying
$\nabla\cdot\bB_i=0$ and $(\nabla\times\bB_i)\times\bB_i=\nabla p_i$.
We use a common toroidal flux $\psi=\Phi_t/(2\pi)$ and Boozer
angles, with consistent choices of the angle origins. The pressure in each
equilibrium is a flux function. The reference is axisymmetric and up-down symmetric. Require the geometric map
$F=X_1\circ X_0^{-1}=\Id+\xi$ to be smooth through the axis, with the regular
extensions of the flux functions and projected covariant quantities used below.

Let $R_c=1+x$, $z=Z$ be cylindrical coordinates and write the reference as
\[
 \bB_0=I(W)\bvecm/R_c,\quad \bvecm=(W_z,1,-W_x),\quad
 W=(hx^2+az^2)/2+O(3),\quad Q=p_{0,W}/I^2,
\]
where $h,a>0$, $I(0)=1$ and $\psi_W\ne0$. For either equilibrium write
$\bB_i^\flat=\beta_i\dd\psi+I_{b,i}\dd\alpha+G_i\dd\zeta$ and
$\bB_i\cdot\nabla=(\partial_\zeta+\iota_i\partial_\alpha)/\sqrt{g_i}$ on scalars.
Set $P=\nabla\xi$, $S=P+P^T$, $J=\det(\bI+P)$, $a_J=J^{-1}$ and define
\[
 \begin{aligned}
 1+v&=(|\bB_1|\circ F)/|\bB_0|,&
 \kappa&=(G_1+\iota_1 I_{b,1})/(G_0+\iota_0 I_{b,0}),\\
 \bc&=\frac{R_c(\iota_1-\iota_0)}{I\sqrt{g_0}}\partial_\alpha X_0,&
 t&=\psi_W(\beta_1-\beta_0)/I,\quad
 \Delta Q=\psi_W(p_{1,\psi}-p_{0,\psi})/I^2 .
 \end{aligned}
\]
All entries of $P$ are in the physical reference frame including rotation of the
cylindrical unit vectors. The components of $\bc$ are axisymmetric and $\bc(0)=0$.

Let $|U|_{[j]}$ be the sum over components and monomials in $x,z$ of degree at most
$j$ of the supremum in $\phi$ of the absolute ordinary Taylor coefficient. Assume
\begin{equation}
 \max\{|P|_{[3]},|\kappa-1|_{[3]},|\bc|_{[3]},|\Delta Q|_{[2]},
                 \sup_{\rm axis}|\xi|\}\le\eta\le 1/10 .                 \label{hyp}
\end{equation}
\begin{theorem}[Two equilibria]\label{finite}
Suppose the reduced Taylor system has the left factor and zero pressure columns
specified below. In the chosen sector of the two equilibria,
\[
 \norm{Hy+Dd}_2\le C_3\eta^2,\qquad |w_*^T(Hy+Dd)|\le C_2\eta^2 .
\]
The constants use only the reference jets, frequency and row normalization. No
existence assumption about intermediate equilibria enters the estimate.
\end{theorem}
\begin{proof}
Denote twice the positive Fourier coefficient in $\phi$ by $[\,\cdot\,]_n$.
Conservation of the contravariant flux density and the Boozer volume element give
\[
 J(1+v)^2=\kappa,\qquad \bB_1\circ F=(\bI+P)\frac{I}{R_cJ}(\bvecm+\bc).
\]
Pulling back the magnetic one-form and subtracting the axisymmetric terms gives
\[
 [R_ca_J(\bI+S+P^TP)(\bvecm+\bc)]_n=R_c^2 t_n\nabla W .
\]
The covariant radial force equation is
\[
 (\partial_\zeta+\iota_i\partial_\alpha)\beta_i
 =G_{i,\psi}+\iota_i I_{b,i,\psi}+\sqrt{g_i}\,p_{i,\psi}.
\]
Subtract the two equations, multiply by $\psi_W R_c^2/(I^2\sqrt{g_0})$ and take
mode $n$. The left side becomes $[R_c(\bvecm+\bc)\cdot\nabla t]_n$ and the right side
$[R_c^2(Q+\Delta Q)J]_n$. Define
\[
 \begin{aligned}
 X&=-2(J-1)v-Jv^2,& N&=J-1-\op{tr}P,\\
 U&=v^2-(\kappa-1)(a_J-1),& V&=(a_J-1)S+a_JP^TP,\\
 L&=\big[(a_J-1)\bI+a_J(S+P^TP)\big]\bc .
 \end{aligned}
\]
Exact cancellation of flux-only terms now yields the residual equations
\begin{equation}\label{res}
 \begin{aligned}
 {}[R_c(\op{div}\xi+2v)]_n&=[R_c(X-N)]_n,\\
 {}[R_c(S+2v\bI)\bvecm-R_c^2t\nabla W]_n
   &=-[R_c(U\bvecm+V\bvecm+L)]_n,\\
 {}[R_c\bvecm\cdot\nabla t+2R_c^2Qv]_n
   &=[R_c^2(QX+\Delta Q(J-1))-R_c\bc\cdot\nabla t]_n .
 \end{aligned}
\end{equation}
The last term retains changes of rotational transform. Products precede projection.
\key{Finite factorization.}
Take the first left side through degree two and the others through three.
Retain radial and vertical displacements through degree three, azimuthal displacement
through four and $v,t$ through three. The transverse derivatives of the discarded
displacements in the strain multiply $W_x$ or $W_z$ of positive degree. This yields
a $46\times55$ matrix $\mathcal A$ with 43 hidden columns. The last twelve
are the ten coefficients of $v_n$ and the two axis amplitudes in reference labels.
Map the latter twelve to $(y,d^\circ)$ by the reference change of variables
$\mathcal C$. In particular, evaluate $|\bB_0|\exp(in(\phi-\zeta))v_n$ at fixed
Boozer labels, and multiply the vertical complex amplitude by $i$ before taking the
real part. More explicitly, if $p_m$ denotes the coefficient of
$\exp(im\alpha)$ at a given radial order in the transformed complex amplitude,
the selected field components are $\Re p_0$ and
$\Re(p_{-m}+p_m),\Re(p_{-m}-p_m)$ for $m>0$. This projection permits other
sectors at the perturbed endpoint. The factorization required is
\[
 T\mathcal A=[0_{3\times43}\ \ [H\ D]\mathcal C],
 \qquad T_{\text{degree-three pressure columns}}=0 .
\]
One can form $T$ from a left kernel of the hidden block by matching the remaining
columns. This also specifies the rows using any nonsingular left normalization.
Multiplying \eqref{res} by $T$ thus recovers $Hy+Dd^\circ$ after taking real parts.
\key{The radial covariant term.}
Only $t_n$ through degree two is needed in the last product since $\bc(0)=0$.
Multiplication by $R_c^2\nabla W$ from scalar degree two to vector degree three
is injective by the Hessian condition. Apply a fixed left inverse to the exact
covariant equation after dropping mode-zero terms. Its right-hand data are
\[
 [R_c\{(a_J-1)\bvecm+a_J(S+P^TP)\bvecm+L\}]_n .
\]
Hence $|(t_n)_{\le2}|_{[2]}\le C_t\eta$ with a computable $C_t$. Differentiating in
$\phi$ costs $n$ on this mode. All remaining maps act on finite polynomials.
\key{Bounds and relabeling.}
The Taylor norm is submultiplicative. Absolute determinant and binomial series bounds
give $|J-1|_{[3]}\le1.06\eta$, $|a_J-1|_{[3]}\le1.2\eta$ and
$|v|_{[3]}\le1.25\eta$. Indeed the quadratic and cubic minors contribute at most
$\eta^2/2+\eta^3/6$. The square-root series has absolute majorant
$1-\sqrt{1-s}$ for its nonconstant part at
$s=(1+1.06)\eta/(1-1.06\eta)$. Every right side used by $T$ is consequently
$O(\eta^2)$, including the last product. Column norms after multiplication by $T$ or
$w_*^TT$ give the two constants for the label axis.

On the reference circle write $\xi=(u_1,f_1,z_1)$. The new angle is
$\phi+\arctan(f_1/(1+u_1))$, with positive angular derivative since its numerator
is at least $(1-\eta)^2-\eta^2$. The new radius differs from $1+u_1$ by at most
$\eta^2/(2(1-\eta))$. Since $|\partial_\phi u_1|\le2\eta$ and
$|\partial_\phi z_1|\le\eta$, the two angular shifts add at most
$2\eta^2/(1-\eta)$ and $\eta^2/(1-\eta)$. Taking real Fourier amplitudes costs
at most a factor two. Thus $\norm{d-d^\circ}\le\sqrt{29}\eta^2/(1-\eta)\le6\eta^2$.
Add $6\norm{D}_F$ and $6\norm{w_*^TD}_2$ respectively to finish.
\end{proof}

\subsection{Obtaining the three rows from a numerical reference}

For an upright reflection-symmetric axis take
\[
 W=(h x^2+a z^2)/2+C x^3+D' xz^2+E x^4+F'x^2z^2+G'z^4+O(5),
 \qquad I'=I L,\qquad p'=I^2 Q ,
\]
where the primes on $I,p$ mean differentiation with respect to $W$. The seven inputs to this calculation are the two Hessian entries $h,a$, the radial coefficients $C,E$, the on-axis value $Q_0$, and the linear coefficients $L_1,Q_1$ in the profile expansions in $W$. The numerical data guide lists the seven inputs for both the 15 MA reference and the 10 MA variant. The variant has central pressure $(10/15)^2$ times that of the reference, approximately 284 kPa.
The Grad--Shafranov equation
$\Delta W=W_x/R_c-L(1+|\nabla W|^2)-R_c^2Q$ gives $L_0=-h-a-Q_0$ and determines
$D',F',G'$ successively by comparing the $x,x^2,z^2$ coefficients.
On a clockwise contour parametrized by $\theta$ define
$\ell=(\bB_0\cdot\nabla\theta)/(\bB_0\cdot\nabla\phi)$ and
$b_\theta=\bB_0\cdot\partial_\theta X_0$ at fixed $\phi$. With
$\iota^{-1}=\langle1/\ell\rangle$, $I_b=\langle b_\theta\rangle$, integrate
\[
 (\zeta-\phi)'=\frac{b_\theta-I_b\iota/\ell}{I+\iota I_b},\qquad
 \alpha'=\iota\big(1/\ell+(\zeta-\phi)'\big)
\]
from the outboard point, where both shifts vanish. The flux follows by integrating
the toroidal field over the cross-section. Series inversion starts at
$x=e_0r\cos\alpha,\ z=-r\sin\alpha/e_0$ with $e_0^4=a/h$, $e_0>0$.

For the six cases of Sec.~\ref{sec:rows}, the reduced hidden rank is 43, the total rank 46,
and all $6\cdot165$ factor entries and the zero pressure columns were checked
over the algebraic extension of the rational inputs. The cylindrical equations
also give a nine-dimensional space of observable coefficients annihilated by
the supplied Boozer rows. Equality of dimensions identifies the two spaces.
An independent numerical calculation using contour quadrature reproduced the
endpoint constants to within $5\cdot10^{-11}$ in absolute value.
Section~\ref{app:constants} specifies the majorants.
This comparison does not bound errors in the supplied reference equilibria.
\key{A rigid tilt.} The geometric norm in \eqref{hyp} cannot in general be replaced by a single Fourier amplitude. Tilt a circular equilibrium rigidly
through angle $\delta$ about a horizontal axis, keeping the original frame for this comparison. Its new radial graph is
$(1+\tan^2\delta\,\sin^2\phi)^{-1/2}$. A radial second harmonic
$\delta^2/4+O(\delta^4)$ appears with unchanged field strength in transported
coordinates. Here $\eta$ is of order $|\delta|$.

\subsection{Explicit residual bounds}\label{app:constants}
Use the equation order in \eqref{res} and the same degree cutoffs. Let $G$ map
the coefficients of a scalar polynomial $b$ through degree two to the covariant
block $R_c^2\nabla W b$ through degree three, filling the other rows with zeros.
Set $E=(G^*G)^{-1}G^*$. Define the following maps on ordinary monomial
coefficients. Here $a$ is scalar, $U$ is a matrix and $z$ a vector.
\[
\begin{array}{c|ccc}
 &\text{divergence}&\text{covariant}&\text{pressure}\\ \hline
 O_1(a)&R_ca&0&R_c^2Qa\\
 O_2(a)&R_ca&0&0\\
 O_3(a)&0&0&R_c^2a\\
 O_4(a)&0&R_ca\bvecm&0\\
 O_5(U)&0&R_cU\bvecm&0\\
 O_6(z)&0&R_cz&0\\
 O_7(\bc\otimes b)&0&0&R_c\bc\cdot\nabla b
\end{array}
\]
The first three maps take degrees zero through two and the next three take
degrees zero through three. In $O_7$ use degrees one and two of $\bc$ paired
with degrees zero through two of $b$. Its toroidal derivative acts as $in$.
The degree-three pressure rows may be discarded after applying the factor,
since their columns in $T$ vanish. In $O_1$ the same coefficient of $X$
contributes to both blocks.

Write $j=1.06$, $a_*=1.2$, $v_*=1.25$, $\eta_0=1/10$,
$h_*=(1+a_*\eta_0)(2+\eta_0)$ and $g_i=\norm{EO_i}_{1\to1}$ for $i=4,5,6$.
For the seven input coefficient vectors in \eqref{res} the respective
$\ell^1$ bounds are $\eta^2$ times
\[
\begin{aligned}
 d_1&=2[2jv_*+(1+j\eta_0)v_*^2],&
 d_2&=2[1/2+\eta_0/6],& d_3&=2j,\\
 d_4&=2[v_*^2+a_*],&
 d_5&=2[2a_*+1+a_*\eta_0],& d_6&=2[a_*+h_*],
\end{aligned}
\]
\[
 d_7=2[a_*g_4+h_*g_5+(a_*+h_*)\eta_0g_6].
\]
In the first six bounds the factor two converts Fourier coefficients to complex
amplitudes. In the last one, apply $E$ to the covariant equation to obtain
$\norm{(t_n)_{\le2}}_1\le d_7\eta$, then multiply by the axisymmetric $\bc$.
No second Fourier factor occurs. Thus for $T_3=T$ and $T_2=w_*^TT$ the
label-axis constants and the final constants are
\[
 C_k^\circ=\sum_{i=1}^7d_i\norm{T_kO_i}_{1\to2},\qquad
 C_3=C_3^\circ+6\norm{D}_F,\qquad
 C_2=C_2^\circ+6\norm{w_*^TD}_2.
\]
Each operator norm in the sum is the largest Euclidean column length.

\section{Higher radial orders on a tube containing the axis}\label{sec:tube}
The small-$R$ laws in the article concern a cubic field. Here the radius stays fixed while the deformation decreases. Use Eq.~\eqref{rows} with $\norm{e}_2\le\chi$ and the same rank hypotheses. Write
\[
  u=|b_2^Td|,\qquad \sigma=\sigma_{\min}(D),\qquad A=|d|.
\]
Index individual angular channels by $m=0,+1,-1,+2,-2,+3,-3$, where a positive or negative sign denotes the cosine or sine component. Put $l=|m|$.
The value of $\sigma$ and the bound $\chi$ depend on the row normalization. The metric in Eq.~\eqref{metric} does not. Fix $0<R\le1$. First suppose $f=P+e_p$,
where $P$ is the Taylor polynomial containing all allowed powers below the integer $p\ge4$ and
$|e_p(r)|_w\le Mr^p$. Let $\mathcal F$ be the class of disk-regular signals
satisfying these data and the three rows, with no further equilibrium equations.
Disk regularity means that the angular harmonics extend smoothly in the two
Cartesian coordinates of the flux disk, with the indicated parity of their jets.
Write $X\asymp Y$ for two-sided bounds by fixed positive multiples of $Y$.
\begin{theorem}[Direction-dependent rates]\label{rates}
For $\chi=0$ and $M>0$, fix all regularity parameters. As $A\to0$, uniformly in the
direction of $d$, one has
\begin{align}
 \inf_{\mathcal F} E_R&\asymp
 \max\{u^{(p+1)/(p-2)}, A^{(p+1)/(p-3)}\} .                            \label{smooth}\\
 \intertext{If instead $f=\sum_{j\ge0}a_jr^j$ with $|a_j|_w\le ML^{-j}$ and $L>R$, then}
 \inf_{\mathcal F} E_R&\asymp
 \max\left\{\frac{u}{(1+\log(1/u))^3},\frac{A}{(1+\log(1/A))^4}\right\}. \label{analytic}
\end{align}
The zero terms are defined by continuity. Constants may depend on the background,
frequency, tube radius and fixed regularity parameters. The upper examples are disk functions. Transfer of the lower estimates
to finite equilibria is subject to the hypotheses of Sec.~\ref{sec:transfer}.
\end{theorem}
\begin{proof}
For $0<s\le R$,
\begin{equation}
 E_R(f)\ \ge\ \frac{s}{R}\left[E_s(P)-Ms^p/\sqrt{p+1}\right]_+ .      \label{remainder}
\end{equation}
In the variable $t=(r/s)^2$ each channel has Gram matrix
$w_m\,\op{diag}(s^{l+2i})\,C\,\op{diag}(s^{l+2i})$ with
$C_{ij}=1/(l+1+i+j)$, $0\le i,j\le b=\lfloor(p-1-l)/2\rfloor$. The inverse is
\[
 (C^{-1})_{ij}=\frac{(-1)^{i+j}A_i A_j}{l+1+i+j},\qquad
 A_i=\frac{(l+1+i+b)!}{(l+i)!\,i!\,(b-i)!}.
\]
Indeed the $j$th inverse column consists of the residues at $-l-1-i$ of the
rational function with these poles, values $\delta_{hj}$ at $h=0,\ldots,b$ and
zero limit at infinity. The numerator follows by scalar Lagrange interpolation.
Take the principal block $J_p(s)$ of the \emph{full inverse} on the ten low
coefficients. With $S_s=HJ_p(s)H^T$, minimum-norm projection gives
\[
 E_s(P)\ge \norm{S_s^{-1/2}Dd}_2-\chi\sqrt{\op{tr}(S_s^{-1})}.
\]
At $\chi=0$ equality is attained by the polynomial optimizer. Simply discarding the
other columns would generally overestimate the minimum.

For an extraction matrix $F$ supported in degrees at most $k$, define
\[
 M_k(F)^2= R^{2k}\sum_{a,i,j}|F_{ai}F_{aj}(J_p(R))_{ij}| .
\]
Scaling each term
shows $s^{2k}\op{tr}(FJ_p(s)F^T)\le M_k(F)^2$. Use $F=w_*^TH,H$ for
$k=2,3$ and abbreviate their constants by $M_2,M_3$. In particular
\begin{equation}
 E_R(f)\ge\max_{k=2,3}\sup_{0<s\le R}
 \frac{s}{R}\left[\frac{v_k s^k}{M_k}-\frac{Ms^p}{\sqrt{p+1}}\right]_+,
 \quad v_2=[u-\chi\norm{w_*}]_+,\quad v_3=[\sigma A-\chi]_+ .           \label{lower}
\end{equation}
For positive $v_k$ the optimizing radius is the smaller of $R$ and
$[(k+1)v_k/(M_k M\sqrt{p+1})]^{1/(p-k)}$. This proves the lower side of
\eqref{smooth}.

For the upper side use only coefficients $20,31c,31s$. The first is $b_2^Td$,
the others have size $O(A)$. Replace each nonzero term $v r^k$ by
$v r^k\varphi(r^2/\delta^2)$ with a fixed smooth cutoff equal to one up to $1/4$
and zero from one onward. Its $p$th derivative is bounded by $C|v|\delta^{k-p}$.
Taking $\delta=c(|v|/M)^{1/(p-k)}$ with sufficiently large fixed $c$ respects the
combined Taylor budget. Its contribution is at most $C|v|\delta^{k+1}/R$.
Without a uniform budget $\delta$ can tend to zero for fixed $d$.

Under the analytic coefficient constraint the remainder constant in
\eqref{remainder} can be taken as $ML^{-p}/(1-R/L)$. From the inverse formula
the extraction norm of degree $j\le3$ at $R$ grows at most as $C_Rp^{j+1}$.
Apply \eqref{lower} at $s=R$ separately for $v=u,A$, with
$p=\max(4,\lceil 2\log(1/v)/\log(L/R)\rceil)$. The tail is $O(v^2)$.

For matching examples replace the cutoff by the minimum-norm polynomial $Q_N$
of degree at most $N$ with $Q_N(0)=1$ in $L^2([0,1],t^k\dd t)$, evaluated at
$t=(r/R)^2$. The same inverse gives
\[
 \int_0^1 t^k Q_N(t)^2\dd t=\frac{1}{(k+1)\binom{N+k+1}{k+1}^2},\qquad
 |[t^i]Q_N|=\frac{\binom{N}{i}\binom{N+k+1+i}{i}}{\binom{k+1+i}{i}}.
\]
Thus $|v|L^k 2^{k+1}[4(1+(L/R)^2)]^N$ bounds the absolute coefficient sum
at $L$. For a sufficiently small positive multiple of $\log(1/|v|)$ as $N$
rounded down, this sum tends to zero. The cost is $O(|v|/(1+N)^{k+1})$.
All added powers lie above degree three and preserve disk parity.
\end{proof}
\subsection{Consequences for actual endpoints}\label{sec:transfer}
If $\eta\le K A$, Theorem \ref{finite} gives $\chi=O(A^2)$.
At directions with $u$ at most a fixed multiple of $A^2$, the second term in each
maximum already controls the first since $2/(p-2)\ge1/(p-3)$.
Elsewhere use the projected residual $C_2\eta^2$ and take the multiple sufficiently
large. The lower rates of Theorem \ref{rates} therefore hold uniformly for such
endpoints when their regularity budgets are known.

For a stronger conditional conclusion define
$|U|_{p,R}=\sum_{j=0}^p (R^j/j!)\sup|\partial_r^j U|$ after composition with $X_0$,
summing components. Suppose $\max\{|P_{\rm geom}|_{p,R},|\kappa-1|_{p,R}\}
\le\nu\le1/10$ where $P_{\rm geom}=\nabla\xi$, and
$\big||\bB_0|\big|_{p,R}\le B_p$. Submultiplicativity, the square-root estimate
and orthogonal projection give the Taylor bound $M=1.25 B_p\nu/R^p$. If both
$\eta,\nu\le K A$ and $0<A\le\min\{1/(10K),\sigma/(2C_3 K^2)\}$ then
\[
 0<c A\le E_R(f)\le 1.25 B_p K A,\qquad
 c=\sup_{0<s\le R}\frac{s}{R}
 \left[\frac{\sigma s^3}{2M_3}-\frac{1.25B_p K}{\sqrt{p+1}}(s/R)^p\right]_+ .
\]
Positivity follows by taking $s$ small. The constants can be conservative. For
the illustrative choices $R=0.1$, $K=100$, $B_p=2$, and $p=6$ for the 15 MA reference at $n=3$, the sufficient range reaches only $A\simeq9.9\times10^{-7}$. The 10 mm example has $A\simeq1.6\times10^{-3}$, well outside that range. None of the assumed derivative budgets has been inferred from the spectra.
\section{An annulus and a finite set of flux surfaces}\label{sec:annulus}
Continuation toward an unobserved axis is ill conditioned. Related high-order reconstruction problems occur even in vacuum~\cite{ruth}. Analytic continuation from an interval to a point in a Bernstein ellipse has a classical power law~\cite{dt,gh}. For the sup-norm problem see Theorem~2.6 of Ref.~\cite{gh}. We include the argument for a flux rms with simultaneous derivative conditions and discrete zeros. The symbol $\lambda$ will now denote a scalar analytic scale, independent of the response weights in Sec.~\ref{sec:hull}.

Fix $0<r_-<r_+$. With $\gamma=r/r_+$, $t=\gamma^2$, $a=(r_-/r_+)^2$, put
\[
 x=x_0+\beta t,\quad x_0=-\frac{1+a}{1-a},\quad \beta=\frac{2}{1-a},\quad
 q=|x_0|+\sqrt{x_0^2-1}=\frac{1+\sqrt a}{1-\sqrt a}.
\]
Here $q$ is an extrapolation factor, unrelated to the safety factor. On this band the
flux rms is $E^2=(1-a)^{-1}\int_a^1 |f|_w^2\dd t$. With a fixed finite derivative
budget, the cutoff in Theorem \ref{rates} can be supported entirely below $r_-$
for small $A$. Hence the minimum can be zero on the whole band.

Use a different analytic regularity class adapted to this interval. With $T_j$
the Chebyshev polynomial of the first kind, assume
\begin{equation}
 f_m(r)=\gamma^{|m|}g_m(x),\qquad
 g_m(x)=\sum_{j\ge0} c_{mj} T_j(x),\qquad
 \N_\lambda^2=\sum_m w_m\sum_{j\ge0}\lambda^{2j}c_{mj}^2\le M^2,\quad \lambda>q .
 \label{N}
\end{equation}
The ellipse $x=(z+z^{-1})/2$, $|z|=\lambda$ encloses the axis point. Parseval on
that circle gives coefficient weights $(\lambda^{2j}+\lambda^{-2j})/4$ for $j>0$
and one at zero, equivalent to \eqref{N}. Define
$\jet g_m=(g_m(x_0),\beta g'_m(x_0))^T$. Column $i=0,1$ of $C_m$ is the
corresponding column of $H$ divided by $r_+^{|m|+2i}$, or zero for degrees above
three. Thus $Cg=\sum C_m\jet g_m=Hy$. The three derivative columns for $0,+1,-1$
form an invertible matrix.
\begin{theorem}[Annulus and Gauss threshold]\label{band}
Let $\omega=1-\log q/\log\lambda$ and $L=\log(M/A)$. Uniformly in axis direction
as $A/M\to0$, for the class \eqref{N} with $Cg=-Dd$,
\begin{equation}
 \inf E \asymp M\left(\frac{A}{M(1+L)}\right)^{1/\omega},\qquad
 n_*=\frac{L+\log(1+L)}{\log(\lambda/q)} .                              \label{bandrate}
\end{equation}
For normalized Gauss--Legendre sampling in $t$, the same bounds hold if the
number $N$ of nodes is at least $n_*+C_0$. If $N\le n_*-C_1$, exact zeros at
every node are possible. $C_0,C_1$ are fixed constants. For arbitrary placements
in the band, order $\log(M/A)$ samples are necessary to exclude exact zeros.
All constants here may depend on the fixed band, scale and matrices. The positive lower bounds persist for $\chi\le cA$ with fixed $c<\sigma$.
\end{theorem}
\begin{proof}
In this proof $n$ denotes a polynomial cutoff, independent of the fixed toroidal harmonic. Truncate $g$ below degree $n$. The uniform remainder on $[-1,1]$ is at most
$CM\lambda^{-n}$ and its first jet at $x_0$ is at most $CMn(q/\lambda)^n$
by the Chebyshev formulas. For any polynomial $P$ of degree below $n$,
$\norm{\jet P}\le Cnq^n\norm P_{L^2(-1,1)}$. To see this, write for $z=|x_0|>1$
the Legendre polynomial
\[
 P_j(z)=\pi^{-1}\int_0^\pi(z+\sqrt{z^2-1}\cos\theta)^j\dd\theta .
\]
The integrand after division by $q^j$ is $(1-c_0\sin^2(\theta/2))^j$ for some
$0<c_0<1$. Integrating on $[0,1/\sqrt{j+1}]$ gives a lower bound. A Gaussian
majorant on the full interval gives the reverse estimate. Thus
$P_j(z)\asymp q^j/\sqrt{j+1}$, and differentiation costs at most a factor
$C(j+1)$. The orthonormalization removes the square root. Apply Cauchy--Schwarz
to the coefficients and sum the geometric bound.
Since $\gamma^{|m|}$ is bounded away from zero on the band,
\[
 \sigma A-\chi\le C n q^n(E+M\lambda^{-n}).
\]
For $N\ge n$, Gauss quadrature integrates the square of the truncated, divided
polynomial exactly. Positivity of its weights handles the remainder. The inequality
therefore holds for either observation rule. Take $n=\lceil n_*+C_0\rceil$.
A sufficiently large shift absorbs the tail, leaving $E\gtrsim A/(nq^n)$, which is
the claimed lower scale.

For the upper bound in channels $0,+1,-1$ choose $g_m$ proportional to $P(x)=T_n(x)/T_n(x_0)$. At the axis
\[
 \left.\frac{\mathrm d}{\mathrm dt}P(x(t))\right|_{t=0}=-\frac{\beta n\tanh(n\log q)}{\sqrt{x_0^2-1}} .
\]
The matrix of the three constraints is a bounded matrix plus this slope times an invertible one. Amplitudes of order $A/n$ suffice.
The norm is at most $C(A/n)(\lambda/q)^n$ and the signal is at most
$CA/(nq^n)$ on the band. Take $n=\lfloor n_*-C_2'\rfloor$ for a large fixed shift.

To hide at all Gauss points use $P_N(x)/P_N(x_0)$ instead. The logarithmic
$t$ derivative at the axis is $-\sum_i 1/t_i$, of magnitude between $N$ and
$N/a$. On the ellipse the integral formula has the factor
$z\cos^2(\theta/2)+z^{-1}\sin^2(\theta/2)$ for $|z|=\lambda$. The same Gaussian
estimate bounds the polynomial by $C\lambda^N/\sqrt{N+1}$. Dividing by
$P_N(x_0)$ costs at most $C\sqrt{N+1}/q^N$, giving the required norm for
$N\le n_*-C_1$. At finitely many small $N$ an extra affine factor equal to one
at the axis can set a sufficiently large fixed slope. Finally,
$\prod_i(1-t/t_i)$ vanishes on any prescribed nodes and has logarithmic
derivative $-\sum_i1/t_i$ at $t=0$. Its ellipse bound is at most $C^N$.
With the same possible affine correction this gives zero data whenever
$N\le c_1\log(M/A)$ for sufficiently small fixed $c_1>0$.
\end{proof}
The two analytic rates use different norms. Sending $r_-$ to zero in
\eqref{bandrate} does not recover Theorem \ref{rates}, since its constants are
not uniform in the gap. For the band used below $q=19/11$. A finite spectrum cannot determine an upper bound on all unobserved radial coefficients.
\section{Minimum analytic norm for signed field data}\label{sec:kernel}
A finite answer for an infinite series is possible using the kernel of \eqref{N}.
Let $B$ evaluate $g_m$ at distinct positive radii, and set
$z_{mi}=b_{im}/\gamma_i^{|m|}$ for signed normalized field coefficients $b_{im}$.
All nodes lie in $(0,r_+]$. Some may be additional inner observations. The objective over the original
core is $E_c^2=\sum_{i\in c}v_i|f(r_i)|_w^2$ with positive weights summing to one.
Inner observations carry zero objective weight and leave the ellipse unchanged.
The scalar evaluation kernel with $s=\lambda^{-2}$ is
\[
 K(x,y)=\sum_{j\ge0}s^jT_j(x)T_j(y)
 =\frac{(1-sxy)h-2s^2u_0}{h^2-4s^2u_0},\quad
 h=1+s^2-2sxy,\quad u_0=(1-x^2)(1-y^2).
\]
This follows by summing the two geometric series from a cosine product, then
continuing analytically. Use the notation $K=BB^*$, $Z=\jet B^*$,
$K_0=\jet\jet^*$, with scalar adjoints in the weighted coefficient space before
multiplication by $w_m$. Hermite interpolation at distinct nodes and the axis
shows that the joint Gram matrix is positive definite.
\begin{prop}[Minimum norm with prescribed samples]\label{price}
For $\tau=0$ minimize $\N_\lambda^2$ with all observations fixed. For $\tau>0$
impose just the inner data, fill core targets with zero and minimize
$\N_\lambda^2+E_c^2/\tau$. In both cases impose $Cg=-Dd$. Put
\[
 \begin{aligned}
 L_m&=(K+\tau\op{diag}(0_{\rm inner},(v_i\gamma_i^{2|m|})^{-1}_{i\in c}))^{-1},&
 S&=\sum_m w_m^{-1} C_m(K_0-ZL_mZ^T)C_m^T,\\
 h_d&=Dd+\sum_m C_m ZL_m z_m,&\alpha&=S^{-1}h_d.
 \end{aligned}
\]
The minimum $\Omega$ and the unique optimizer are
\begin{align*}
 \Omega&=\sum_m w_m z_m^TL_m z_m+h_d^T\alpha,\\
 g_m&=B^*L_m z_m-w_m^{-1}(\jet^*-B^*L_mZ^T)C_m^T\alpha .
\end{align*}
\end{prop}
\begin{proof}
At the soft nodes add residuals with squared norm
$\sum_{i,m} w_m v_i\gamma_i^{2|m|}|\delta_{mi}|^2/\tau$ and constrain
$Bg_m+\delta_m=z_m$. This adds the diagonal term in $L_m^{-1}$ to the Gram
matrix. The first orthogonal projection matches these data. Its remaining jet Gram
matrix is the Schur complement $K_0-ZL_mZ^T$. A second orthogonal projection
enforces the three rows. Positivity and full row rank imply $S>0$. The squared
lengths add, and restricting back to the original coordinates gives the stated $g_m$.
\end{proof}
Define $p_m=w_m L_mz_m+L_mZ^TC_m^T\alpha$ and
$g_i^\#=(\sum_m p_{mi}^2/(w_m\gamma_i^{2|m|}))^{1/2}$.
If the row error is bounded by $\chi$ and angular errors on prescribed data by
$\epsilon_i$, write $U=\chi\norm{\alpha}+\sum_i g_i^\#\epsilon_i$.
For $\tau=0$ the fixed supporting direction of the minimum norm gives
$\N_\lambda\ge[\sqrt\Omega-U/\sqrt\Omega]_+$ if $\Omega>0$.
To test a zero-core prediction against an unknown core of size $E_c$, add
$E_c(\sum_{i\in c}(g_i^\#)^2/v_i)^{1/2}$ to $U$ in place of individual core errors.
For $\tau>0$ charge errors only on inner data. Since $p_m,\alpha$ are the
half-gradients with respect to the target vectors and drive, the tangent plane
of the quadratic objective and direct substitution give
\[
 E_c^2\ge \tau[\Omega-M^2-2U]_+,\quad
 E_\tau^2=\tau^2\sum_{i\in c}(g_i^\#)^2/v_i,\quad
 \N_\tau^2=\Omega-E_\tau^2/\tau .
\]
The last two quantities belong to the nominal optimizer. If $\N_\tau\le M$ and
the nominal data are allowed, this supplies a feasible upper bound. Any rational
trial $\tau$ can certify both inequalities without certifying a numerical search.

A drive uncertainty $\norm{\Delta d}\le\delta$ costs an additional
$\delta\norm{D^T\alpha}$. Changes in the background matrices require a separate
bound such as $\norm{\Delta H}\norm y+\norm{\Delta D}A$ in $\chi$.

\section{What the signed samples can distinguish}\label{sec:samples}

\subsection{A common axis and two possible radial continuations}

Use the seven signed channels of the shaped $\aminus$ equilibrium at 801 radial nodes. We divide the field by $\Bax$, the recorded axis harmonic by $\Rax$, and convert $\rho$ to $r$ using the archived flux scale. We impose the three rows at $\chi=0$ as a conditional diagnostic. The applicability of zero residual at finite amplitude has not been established.
Write $F_\lambda$ for the least norm \eqref{N} compatible with the signed samples and $Z_\lambda$ for the least norm with those twelve core samples set to zero. Both problems prescribe the same axis and equations. A zero-core alternative is a different field profile. It need not fit the original core data. The comparison asks whether an upper bound on regularity that allows one profile could also allow the other.

For the twelve nodes alone $F_\lambda/Z_\lambda>4.06$ for every $\lambda>19/11$. Below we prove a stronger assertion for a common fit across scales. The result depends on the data. For translations alone $F_4/Z_4\simeq0.65$.

\begin{figure}[!htbp]
\centering
\includegraphics[width=.92\linewidth]{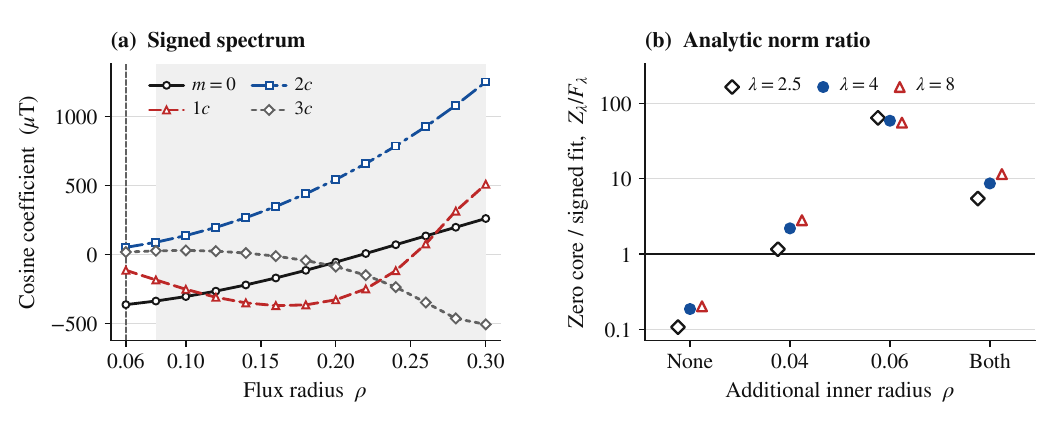}
\caption{(a) Four signed $n=3$ channels for $\aminus$ on the 801-node grid. The dashed line marks $\rho=0.06$. Shading denotes the core. (b) Minimum analytic norm for a zero core divided by that for a fit, at fixed inner data. Below unity the zero core costs less. Symbols are offset horizontally.}
\label{fig:samples}
\end{figure}

Now add a signed observation at $\rho=0.06$ to \emph{both} problems. Keep the original analytic ellipse and give this observation zero weight in the core rms. Denote the new costs by $F_\lambda^+$ and $Z_\lambda^+$. The ratio reverses, with
\begin{equation}
  9.1707 < \inf_{\lambda>19/11} Z_\lambda^+/F_\lambda^+ < 9.1708.
  \label{sep}
\end{equation}
In Fig.~\ref{fig:samples}(b) all displayed scales for this one additional point give much larger ratios. The infimum requires control close to the open endpoint. Requiring the signed values at both $0.04$ and $0.06$ can lower the ratio relative to $0.06$ alone because \emph{both} minimum norms change.

\subsection{A conditional lower bound and a control comparison}

Let $v,x$ denote, respectively, a lower bound on the zero-core norm and an upper bound on the fit norm on a scale interval. Assume independently that $\N_\lambda\le k F_\lambda^+$ for some admissible scale. For the zero-core representer at the lower end of each interval, divide the bounds on the action of the row error, inner angular error, and unknown core rms in Sec.~\ref{sec:kernel} by the representer norm. Denote the resulting coefficients by $c,h,j$. Then
\[
 E_c\ \ge\ \min_{\rm intervals}\frac{[v-kx-c\chi-h\epsilon_{\rm in}]_+}{j}.
\]

\begin{samepage}
For the infinite tail, first divide the support inequality by $(\lambda/16)^{13}$. For $k=2$ and $\varepsilon_B=\Bax\epsilon_{\rm in}$, taking separate lower bounds on $(v-2x)/j$, $(v-2x)/c$, and $(v-2x)/h$ gives, with conservative rounding,
\[
 \Bax E_c\ge 0.637\,\mu{\rm T}
 \left[1-\frac{\chi}{1.12}-\frac{\varepsilon_B}{14.4\,\mu{\rm T}}\right]_+ .
\]
\end{samepage}
These thresholds apply to the assumed norm and row normalization. The fit gives no independent upper bound on the norm of an actual field, and the thresholds are not error estimates for the computation.

Removing all three compatibility equations leaves the infimum in the same interval \eqref{sep}. Thus radial regularity alone can account for the large ratio, to this precision. To separate the two effects, take $\lambda=4$ and fix a common absolute budget at the pure interpolation threshold for a zero core (approximately 597 in the norm \eqref{N}, with upward rounding specified in the archive). The inner datum at $0.06$ remains fixed. Table~\ref{tab:split} compares the resulting minima. The difference between the last two rows is a change of sign of the \emph{entire algebraic drive} with observations fixed. This is a different test from the physical reversal of the vertical component in Eq.~\eqref{targets}.

\begin{table}[!htbp]
\caption{Effect of the compatibility equations at a common analytic budget and $\lambda=4$. Each value is a minimum over a class of radial functions, in the seven observed channels.}
\label{tab:split}
\centering
\begin{tabular*}{.78\linewidth}{@{\extracolsep{\fill}}lr@{}}
\toprule
Constraints in addition to the inner datum & Minimum core rms ($\mu$T)\\
\midrule
Interpolation alone &0\\
Homogeneous equations, $Cg=0$ &2.685\\
Recorded drive, $Cg=-Dd$ &2.679\\
Opposite drive, $Cg=+Dd$ &2.691\\
\bottomrule
\end{tabular*}
\end{table}

The recorded drive lowers the minimum by about $6$ nT relative to the homogeneous equations. In the objective of Proposition~\ref{price} the signed data produce a cross term. At a common $\tau$ the even part of $\Omega(d)-\Omega(0)$ is $\norm{S^{-1/2}Dd}^2$. The identity need not survive separate optimization of $\tau$ at a fixed budget.

\subsection{A single zero-core alternative for all scales}
The minimizing function may depend on $\lambda$. Write
$\pi(x)=\prod_{i=1}^{12}\frac{x-x_i}{x_0-x_i}$. A fit of degree at most 12 exists
by adding $\pi$ times seven amplitudes to $\calI z$, since $C\pi$ acting on
those amplitudes has rank three. A single vanishing $G$ with
$\N_\lambda(G)\le F_\lambda$ at every scale would therefore have degree at most
12 by taking $\lambda\to\infty$. Such $G$ must be $\pi$ times a constant vector.
At $\lambda=2.5$ the smallest norm for such a polynomial is more than 1.7 times the fit cost. Therefore no single vanishing polynomial can lie below all separate minima.
\begin{prop}[Two fixed alternatives for the archived input]\label{joint}
For every single function $g$ fitting the twelve samples and the three rows there
exists one of two fixed polynomials $G_{12},G_{13}$ such that
\[
 BG=0,\qquad CG=-Dd,\qquad 2\N_\lambda(G)\le\N_\lambda(g)
 \quad\text{for all }\lambda>19/11 .
\]
The comparison concerns a single coefficient sequence for which $\N_{\lambda_0}<\infty$ at some $\lambda_0>q$. The right-hand norm may be infinite at some scales. Consequently any collection of scale budgets
that accepts a common fit also accepts a common vanishing alternative.
\end{prop}
\begin{proof}
The comparisons below use outward rounding as detailed in Sec.~\ref{app:intervals}. Minimize $\N_3$ under the three rows over $\pi a$ and
$\pi(a+b(x-x_0))$ to obtain $G_{12}$ and $G_{13}$. Set
$R_h^2=\sum_m w_m\sum_{j\ge13}8^{2(j-13)}c_{mj}^2$ and $r_*=1.7\cdot10^{-8}$.
If $R_h\ge r_*$ use $G_{13}$. Above 8, $\N_\lambda(g)\ge r_*\lambda^{13}$
while $\N_\lambda(G_{13})/\lambda^{13}$ decreases weakly. Thus $\N_\lambda(g)/\N_\lambda(G_{13})\ge2.08238$ there. On the 129 finite intervals up to 8 the endpoint method gives at least
2.16112.

Otherwise split $g=b+h$ at degree 12, with $h$ the high tail. For $0\le k\le12$
use the coefficients of $\pi$ to define
\[
 m_k=\sum_{j=k}^{12}q^{2j}\pi_j^2,\quad
 \ell_k b=m_k^{-1}\sum_{j=k}^{12}q^{2j}\pi_j b_j,\qquad
 M_k=(I-\pi\ell_k)\calI .
\]
Componentwise $b=\pi a+M_k(z-Bh)$ with $a=\ell_k b$. These terms are orthogonal
on this weighted suffix. Set $Ua=C(\pi a)$, $W=\op{diag}(w_m)$,
$h_k=Dd+CM_kz$, $\alpha_k=(UW^{-1}U^T)^{-1}h_k$, and $T_k^2=\alpha_k^Th_k$.
Testing $Ua=-h_k-(C-CM_kB)h$ against $\alpha_k$ gives
\[
 \norm{a}_W\ge T_k-r_*\,\norm{(C-CM_kB)^*\alpha_k}_{h,*}/T_k .
\]

The dual norm uses only degrees at least 13 and weights defining $R_h$.
Subtract degrees 0 through 12 from the kernel at 8 and multiply the remaining
Gram by $8^{26}$. The 13 lower ratios against the amplitude norm of $G_{12}$
are all at least 2.15608. Thus all weighted suffix sums of squares dominate
the corresponding ones of $2G_{12}$. Summation by parts with increasing weights
$(\lambda/q)^{2j}$ proves the assertion. All evaluations at $q$ here concern
polynomials.
\end{proof}

\subsection{Interval comparisons for analytic norms}\label{app:intervals}
For a set of $s$ nodal values, interpolation by polynomials of degree below
$s$ gives a right inverse $\calI$ of $B$ on each channel. Put
$W=\op{diag}(w_m)$ and let $\pi$ have degree $s$, vanish at the nodes and
equal one at $x_0$. On the unbounded scale interval we use the following two
estimates at $\lambda_0=16$.
\begin{enumerate}
\item An admissible polynomial $p=\calI z+\pi a$ of degree at most $s$
satisfies $\N_\lambda(p)\le(\lambda/\lambda_0)^s\N_{\lambda_0}(p)$.
Choose $a$ by constrained least squares at $\lambda_0$.
\item Every feasible $g$ obeys
$L g=b$ with $L=C-C\calI B$, $b=-Dd-C\calI z$. For any real three-vector
$\alpha$, the functional $L^*\alpha$ has no coefficient below degree $s$.
Its dual norm at $\lambda$ is bounded by
$(\lambda_0/\lambda)^s\norm{L^*\alpha}_{\lambda_0,*}$.
For example, take $\alpha=(LL^*)^{-1}b$ with the adjoint at $\lambda_0$
when this inverse exists. Testing against $\alpha$ gives the corresponding
lower bound with the same growth factor as in the first estimate.
\end{enumerate}
In the first calculation $s=12$ and the polynomial supplies the upper bound on
the cost of vanishing. With the additional observation $s=13$ and the polynomial
supplies the upper bound on fitting. If the compatibility conditions are removed,
one uses the leading coefficient of the interpolant and exponent $s-1$ instead.
On a finite interval $[\lambda_1,\lambda_2]$ the norm at the left endpoint is a
lower bound for every fixed function in the interval. A dual inequality calculated
there therefore remains valid throughout. The upper bound is evaluated
at the right endpoint. Dropping the rows at $q$ avoids evaluating a derivative
on the ellipse boundary.

All nodal kernel entries and their derivatives at rational parameters are
rational. The compatibility input is given in powers $1,e_0,e_0^2,e_0^3$
with $e_0^4=a/h$ using the Hessian coefficients of Section~\ref{sec:finite}. The code encloses the positive root by rational endpoints,
propagates intervals through the three-dimensional solve and rounds square
roots outwards. For the absolute-budget comparisons in Table~\ref{tab:split},
a numerical search proposes a rational $\tau$. The two inequalities following
Proposition~\ref{price} are then checked at that value.
The numerical archive gives the scale subdivisions and the interval comparisons for the tail, the endpoint, and the additional data. A separate series calculation checks these values numerically. A trial point strictly inside the permitted range provides the upper bound in Eq.~\eqref{sep}. No attainment at the excluded endpoint is required.

\end{document}